\documentclass[amsmath]{aastex702}

\received{XXX}
\revised{XXX}
\accepted{XXX}

\usepackage{pdflscape,rotate}

\makeatletter
\let\DRfourLandscapeRotate\LS@rot
\let\LS@rot\@undefined
\makeatother

\usepackage{CJKutf8}

\newcommand{\tablecitealp}[1]{
  \begingroup
  \edef\tablecitetmp{\endgroup\noexpand\citealp{\detokenize{#1}}}
  \tablecitetmp
}

\newsavebox{\MLUcitation}

\begin{document}

\title{\emph{Gaia} DR4 Orbital and Mass Constraints on 14 Binaries Proposed to Host Black Holes}

\author[orcid=0000-0003-0936-7186,sname='Wen']{Shangyu Wen (\begin{CJK*}{UTF8}{gbsn}文尚宇\end{CJK*})}
\affiliation{Shanghai Astronomical Observatory, Chinese Academy of Sciences, 80 Nandan Road, Shanghai 200030, PR China.}
\affiliation{School of Astronomy and Space Sciences, University of Chinese Academy of Sciences, No. 19(A) Yuquan Road, Beijing 100049, PR China.}
\email[]{shangyuwen@shao.ac.cn}

\author[orcid=0000-0002-9346-0211,sname='Liao']{Shilong Liao (\begin{CJK*}{UTF8}{gbsn}廖石龙\end{CJK*})}
\affiliation{Shanghai Astronomical Observatory, Chinese Academy of Sciences, 80 Nandan Road, Shanghai 200030, PR China.}
\affiliation{School of Astronomy and Space Sciences, University of Chinese Academy of Sciences, No. 19(A) Yuquan Road, Beijing 100049, PR China.}
\email[show]{shilongliao@shao.ac.cn}

\correspondingauthor{Shilong Liao}

\begin{abstract}
    Dynamical mass measurements are essential for determining the nature of binary companions. We revisit the orbits and companion masses of 14 binaries reported as confirmed or candidate black hole (BH) hosts, including systems subsequently interpreted as binaries with two luminous stars. We combine \emph{Gaia} DR4 epoch astrometry with \emph{Gaia} and ground-based radial velocity (RV) measurements where available. We fit dark-companion orbits and, for systems with evidence of companion light, model the contributions of both stars to the photocentric orbit. Our joint orbital solutions for \emph{Gaia} BH1--3 yield BH masses consistent with published measurements. For G3425, separate fits to the blue- and red-band RVs give companion masses of about $3.5\,M_{\odot}$, adopting a primary mass of $2.66\,M_{\odot}$. For BG~Gem, the dark-companion fit gives a 95\% lower credible bound on the companion mass of $3.33\,M_{\odot}$. Excluding low-precision ground-based RVs increases the inferred mass function under both companion assumptions. For V723~Mon and 2MASS~J04123153+6738486, neglecting companion light affects the inferred orbital parameters and dynamical masses, whereas the dark- and luminous-companion joint fits for 2MASS~J05215658+4359220 give similar astrometric mass functions. For several binaries the orbit is poorly constrained, leaving the masses uncertain. Even when the photocentric orbit is well measured, the component masses can depend on the adopted mass-ratio prior. Independent spectroscopic constraints on the mass and flux ratios help resolve this ambiguity.
\end{abstract}


\section{Introduction\label{sect:intro}}

Dynamical measurements of stellar-mass black holes (BHs) constrain models of massive-star evolution and compact-object formation. Much of the observational evidence for stellar-mass BHs comes from X-ray binaries and gravitational-wave sources. Binary orbits also provide dynamical measurements of dormant BH masses \citep{2024A&A...686L...2G}.
The orbital motion of the visible stars revealed the unseen companions in \emph{Gaia} BH1 and BH2 \citep{2023MNRAS.518.1057E,2023MNRAS.521.4323E}. More recently, \emph{Gaia} astrometry revealed \emph{Gaia} BH3, a $32.70\pm0.82\,M_\odot$ BH orbiting a metal-poor giant \citep{2024A&A...686L...2G}.

For an assumed primary mass, the mass function of a single-lined spectroscopic binary gives a lower bound on the companion mass for an edge-on orbit. Even with a measured inclination, the inferred companion mass depends on the adopted primary mass. One example is 2MASS~J05215658+4359220 (hereafter J0521), for which \citet{2019Sci...366..637T} inferred a companion mass of $3.3^{+2.8}_{-0.7}\,M_\odot$ and suggested a low-mass BH or a massive neutron star.
\citet{2020Sci...368.3282V} argued that adopting a lower mass of approximately $1\,M_\odot$ for the visible giant would reduce the minimum companion mass to $1.8\,M_\odot$, allowing the observations to be explained by a close pair of main-sequence stars.
Subsequent ultraviolet and optical spectroscopy favored a model containing a red giant and a subgiant \citep{2024ApJ...976..131B}.

Mass transfer complicates the choice of primary mass. A stripped star can be overluminous for its present mass, so single-star evolutionary models can overestimate its mass.
The broad absorption lines of a rapidly rotating companion may be difficult to detect \citep{2022MNRAS.512.5620E}.
V723~Mon was initially proposed as a host of a mass-gap BH \citep{2021MNRAS.504.2577J}.
Using spectroscopy, \citet{2022MNRAS.512.5620E} found that both V723~Mon and 2MASS~J04123153+6738486 (hereafter J0412) are best explained by low-mass stripped giants with more massive subgiant companions.
HR~6819 was initially interpreted as a triple containing a BH \citep{2020A&A...637L...3R}.
Spectral disentangling favored a binary containing a stripped star and a Be star \citep{2020A&A...641A..43B}
and spatially resolved observations subsequently confirmed the close binary \citep{2022A&A...659L...3F}.
Dynamical mass measurements of HR~6819 have helped constrain models of mass transfer \citep{2025A&A...694A.208K,2026A&A...705A.225P}.
The dynamical masses used to assess a BH candidate can thus also constrain its history of mass transfer.

Combining astrometry with radial velocity (RV) measurements can constrain the inclination and improve dynamical mass estimates. However, in an unresolved binary, astrometry traces the orbit of the photocenter. If both stars contribute light, the photocentric displacement depends on the mass ratio and the flux ratio in the astrometric passband \citep{2026OJAp....972274E}.
When the mass ratio and flux ratio are close, the photocenter can move very little even as the stars orbit each other. Dynamical mass inference from joint astrometric and RV fits therefore depends on the companion's flux contribution.

Before \emph{Gaia} DR4 epoch astrometry and epoch RVs became available, joint orbital analyses generally relied on catalog-level astrometric information and ground-based RV measurements. \emph{Gaia} BH1 and BH2 were identified as BH binaries by combining their DR3 astrometric and astrometric-spectroscopic orbital solutions, respectively, with ground-based RV measurements \citep{2023MNRAS.518.1057E,2023MNRAS.521.4323E}. For G3425, \citet{2024NatAs...8.1583W} jointly modeled LAMOST RVs and astrometric data from \emph{Gaia} DR2 and DR3 catalogs, inferring a companion mass of $3.6^{+0.8}_{-0.5}\,M\odot$ in a nearly circular orbit. \citet{2026A&A...710A.398L} also used the \emph{Gaia} DR3 astrometric excess noise to constrain the inclinations of binaries with known spectroscopic orbits. With \emph{Gaia} DR4 epoch astrometry, the individual astrometric measurements can enter the orbital fit alongside the RVs.

We revisit 14 binaries previously reported in the literature as confirmed or candidate BH hosts, including binaries whose BH interpretations have subsequently been challenged or ruled out. Each has a \emph{Gaia} DR3 source identifier and a reported orbital period of at least 10 days. We combine \emph{Gaia} DR4 epoch astrometry with RV measurements, where available, to constrain their orbits and component masses. We also investigate how accounting for the companion's flux contribution affects the inferred orbital parameters and dynamical masses.

\section{Data\label{sect:data}}
\subsection{Sample selection\label{sect:sample}}

We compiled our sample from studies reporting confirmed or candidate BH binaries. We required a \emph{Gaia} DR3 source identifier and a reported orbital period of at least 10 days. The initial list also included LB-1 (\emph{Gaia} DR4 3425096028970503168) and AS~386 (\emph{Gaia} DR4 2061686870220386816), which are studied separately (Wen et al. in prep.; Wen \& Liao in prep.). The resulting sample consists of 14 binaries, including the three known \emph{Gaia} BH binaries, other proposed BH hosts, and binaries for which later observations favored or established a luminous companion. MWC~656, for example, entered the sample through its proposed BH interpretation \citep{2014Natur.505..378C}, while subsequent ultraviolet spectroscopy identified a hot companion \citep{2026A&A...708A.187M}.

Table~\ref{tab:sample_properties} lists the source identifiers, DR3 parallaxes, reference orbital parameters, and numbers of astrometric and RV measurements. The table cites the sources of the reference orbits and ground-based RVs for each target. We designate the star whose RVs we model as the primary, irrespective of its mass or luminosity. For BE~Lyn, the reference period and eccentricity come from the light-travel-time orbit proposed by \citet{2026ApJ..1001L..38N}, rather than an RV orbit.

\clearpage
\begin{landscape}
\makeatletter
\let\LS@rot\DRfourLandscapeRotate
\makeatother
\startlongtable
\begin{deluxetable}{cc|ccccccc|p{100pt}p{120pt}}
    \centerwidetable
    \tabletypesize{\footnotesize}
    \tablewidth{0pt}
    \setlength{\tabcolsep}{3pt}
    \setlength{\textwidth}{\linewidth}
    \tablecaption{Properties of the sample.\label{tab:sample_properties}}

    \tablecolumns{11}
    \tablehead{
        \emph{Gaia} DR4 \texttt{source\_id} & Alias & $\varpi_{\rm DR3}$ (mas) & $P_{\rm ref}$ (d) & $e_{\rm ref}$ & $K_{1,\rm ref}$ (km/s) & $N_{\rm AL}$\tablenotemark{a} & $N_{\text{Gaia RV}}$\tablenotemark{b} & $N_{\text{GND RV}}$\tablenotemark{c} & Orbital params. Ref.\tablenotemark{d} & RV Ref.\tablenotemark{e}
    }
    \startdata
    207628584632757632 & J0521 & $0.3996\pm0.0157$ & $83.205\pm0.064$ & $0.00476\pm0.00255$ & $44.615\pm0.123$ & 665 & 14 & 14 & \tablecitealp{2019Sci...366..637T} & \tablecitealp{2019Sci...366..637T,2022ApJS..259...35A} \\
490450875403620352 & J0412 & $0.2310\pm0.0130$ & $81.1643\pm0.0029$ & $0$\textsuperscript{f} & $41.038\pm0.138$ & 1424 & 86 & 14 & \tablecitealp{2022MNRAS.516.5945J} & \tablecitealp{2022MNRAS.516.5945J} \\
819077377476613888 & BE~Lyn & $3.9741\pm0.0237$ & $5811^{+29}_{-30}$\textsuperscript{g} & $0.9989^{+0.0008}_{-0.0021}$\textsuperscript{h} & --- & 745 & 32 & 0 & \tablecitealp{2026ApJ..1001L..38N} & --- \\
1982359580155628160 & MWC~656 & $0.4860\pm0.0185$ & $59.037\pm0.014$ & $0.071\pm0.028$ & $16.5\pm3.1$ & 1048 & 0 & 47 & \tablecitealp{2026A&A...708A.187M} & \tablecitealp{2023A&A...677L...9J,2026A&A...708A.187M} \\
3104145904761393408 & V723~Mon & $2.1748\pm0.0331$ & $59.9398\pm0.0020$ & $0$\textsuperscript{f} & $65.150\pm0.125$ & 694 & 3 & 95 & \tablecitealp{2021MNRAS.504.2577J} & \tablecitealp{2021MNRAS.504.2577J} \\
3425138463244391680 & ALS~8814 & $0.4434\pm0.2938$ & $176.55$ & $0.31\pm0.02$ & $51.6\pm1.5$ & 549 & 0 & 40 & \tablecitealp{2025OJAp....8E.128E} & \tablecitealp{2025arXiv250523151A} \\
3425577610762832384 & G3425 & $0.7014\pm0.0446$ & $879.11^{+3.22}_{-2.57}$ & $0.05\pm0.01$ & $22.91^{+0.13}_{-0.14}$ & 716 & 41 & 60\textsuperscript{i} & \tablecitealp{2024NatAs...8.1583W} & \tablecitealp{2024NatAs...8.1583W} \\
3430457002856349952 & BG~Gem & $0.2057\pm0.0197$ & $91.60\pm0.55$ & $0$\textsuperscript{f} & $71.7\pm3.4$ & 507 & 23 & 232 & \tablecitealp{2002AJ....124.1054K} & \tablecitealp{2002AJ....124.1054K,2000AJ....119..890B} \\
4318465066420528000 & \emph{Gaia}~BH3 & $1.6443\pm0.0690$ & $4253.1\pm98.5$ & $0.7291\pm0.0048$ & --- & 558 & 17 & 4 & \tablecitealp{2024A&A...686L...2G} & \tablecitealp{2024A&A...686L...2G} \\
4373465352415301632 & \emph{Gaia}~BH1 & $2.0700\pm0.1167$ & $185.387\pm0.003$ & $0.43230\pm0.00002$ & $65.3785\pm0.0009$ & 566 & 24 & 139 & \tablecitealp{2024PASP..136a4202N} & \tablecitealp{2024PASP..136a4202N,2023MNRAS.518.1057E,2023AJ....166....6C} \\
4657679968549413376 & VFTS~243 & $-0.0468\pm0.0244$ & $10.4031\pm0.0004$ & $0.017\pm0.012$ & $81.4\pm1.3$ & 574 & 0 & 51 & \tablecitealp{2022NatAs...6.1085S} & \tablecitealp{2017A&A...598A..84A} \\
5870569352746779008 & \emph{Gaia}~BH2 & $0.6721\pm0.1045$ & $1276.7\pm0.6$ & $0.5176\pm0.0009$ & $25.23\pm0.04$ & 1272 & 22 & 48 & \tablecitealp{2023MNRAS.521.4323E} & \tablecitealp{2023MNRAS.521.4323E} \\
5881100234598293248 & HD~130298 & $0.3918\pm0.0156$ & $14.62959\pm0.000854$ & $0.457\pm0.007$ & $71.78\pm0.68$ & 733 & 20 & 12 & \tablecitealp{2022A&A...664A.159M} & \tablecitealp{2022A&A...664A.159M} \\
6649357561810851328 & HR~6819 & $2.7122\pm0.1187$ & $40.3261\pm0.0013$ & $0.0289\pm0.0058$ & $61.15\pm0.88$ & 670 & 0 & 63 & \tablecitealp{2025A&A...694A.208K} & \tablecitealp{2020A&A...641A..43B} \\

    \enddata

    \tablenotetext{a}{Number of retained individual along-scan CCD measurements (\texttt{used\_by\_agis\_al=true}).}
    \tablenotetext{b}{Number of retained \emph{Gaia} single-lined RV measurements (\texttt{rv\_validity\_flag=true}).}
    \tablenotetext{c}{Number of retained ground-based RV measurements, summed across the two channels for G3425.}
    \tablenotetext{d}{Source(s) of the adopted reference orbital parameters.}
    \tablenotetext{e}{Source(s) of the ground-based RV measurements.}
    \tablenotetext{f}{Eccentricity fixed to zero in the literature solution.}
    \tablenotetext{g}{Period from a proposed light-travel-time-effect orbit based on pulsation timings.}
    \tablenotetext{h}{Eccentricity from the same proposed orbit as the period.}
    \tablenotetext{i}{The 60 ground-based RVs comprise 30 from the blue channel and 30 from the red channel. Each joint fit uses one channel together with the same \emph{Gaia} data.}
\end{deluxetable}
\clearpage
\end{landscape}

\subsection{\emph{Gaia} epoch astrometry\label{sect:gaia_ast}}

\emph{Gaia} DR4 is based on 66 months of observations, from 2014 July 25 to 2020 January 20.\footnote{\url{https://www.cosmos.esa.int/web/gaia/dr4}} We used the along-scan (AL) abscissa and its uncertainty, the observation time, scan position angle, and AL parallax factor.

We retained only CCD measurements with \texttt{used\_by\_agis\_al=true}. We converted the observation times to barycentric Julian dates (BJD) in barycentric coordinate time (TCB) by applying the barycentric time corrections provided in the \emph{Gaia} DR4 \texttt{epoch\_astrometry} catalog. Table~\ref{tab:sample_properties} gives the retained AL measurement count for each target.

We also used the pre-release epoch astrometry of \emph{Gaia} BH3 published by \citet{2024A&A...686L...2G} to check our orbital fit against their published solution. The pre-release used preliminary processing pipelines and calibrations, thus can differ from their DR4 data. We retained measurements with an outlier flag of zero, following the data selection used for the combined astrometric and spectroscopic solution in \citet{2024A&A...686L...2G}. The observation times in this data set are already given in BJD (TCB).

\subsection{\emph{Gaia} radial velocities\label{sect:gaia_rv}}

We used \emph{Gaia} DR4 epoch RVs where available. We retained only measurements with \texttt{rv\_validity\_flag=true}. The RVs are given in the Solar System barycentric reference frame. Adding the Julian date offset of 2455197.5 gives the observation times in BJD (TCB). Table~\ref{tab:sample_properties} gives the retained \emph{Gaia} RV counts.

For the validation fit, we used 17 pre-release \emph{Gaia} BH3 RV measurements published by \citet{2024A&A...686L...2G}. The pre-release RV measurements for \emph{Gaia} BH3 were produced using the pipeline at that time and may therefore differ from those in the final DR4. The published times are already in BJD (TCB) and the velocities are barycentric.

\subsection{Ground-based radial velocities\label{sect:gnd_rv}}

We included published ground-based RVs for 13 of the 14 systems. The BE~Lyn fit uses only the \emph{Gaia} data. For each data set, we checked the original publication and relevant documentation for the measured component, RV reference frame, and time convention. Table~\ref{tab:gnd_rv} summarizes the ground-based RV data sets, the numbers of retained measurements, the median of the adopted measurement uncertainties, and the original or assumed RV reference frames.

\clearpage
\begin{landscape}
\makeatletter
\let\LS@rot\DRfourLandscapeRotate
\makeatother
\begin{deluxetable}{ll|ll|cc|lll}
    \centerwidetable
    \tabletypesize{\footnotesize}
    \tablewidth{0pt}
    \setlength{\tabcolsep}{3pt}
    \setlength{\textwidth}{\linewidth}
    \tablecaption{Ground-based radial velocity data used in this work.\label{tab:gnd_rv}}
    \tablehead{
        \emph{Gaia} DR4 \texttt{source\_id} & Alias & Ref. & Table & $N_{\text{GND RV}}$\textsuperscript{a} & Median $\sigma_{\rm RV}$ (km/s) & Time & Time scale & RV frame\textsuperscript{b}
    }

    \tablecolumns{9}
    \startdata
    207628584632757632 & J0521 & \tablecitealp{2019Sci...366..637T} & S2 & 11 & 0.087 & HJD & UTC & B\textsuperscript{c,d} \\
 &  & \tablecitealp{2022ApJS..259...35A} & SDSS DR17 & 3 & 0.04468 & JD\textsuperscript{e} & TAI & B \\
490450875403620352 & J0412 & \tablecitealp{2022MNRAS.516.5945J} & 2 & 14 & 0.1 & BJD & TDB & B\textsuperscript{d} \\
819077377476613888 & BE~Lyn & \textemdash & \textemdash & 0 & \textemdash & \textemdash & \textemdash & \textemdash \\
1982359580155628160 & MWC~656 & \tablecitealp{2023A&A...677L...9J} & A.1 & 18 & 2.65 & BJD & TDB & B\textsuperscript{c} \\
 &  & \tablecitealp{2026A&A...708A.187M} & D.1 & 29 & 4.04 & MJD\textsuperscript{e} & UTC & B \\
3104145904761393408 & V723~Mon & \tablecitealp{2021MNRAS.504.2577J} & 7 & 87 & 0.185 & BJD & TCB\textsuperscript{*} & B\textsuperscript{f} \\
 &  & \tablecitealp{2021MNRAS.504.2577J} & 8 & 8 & 0.1 & BJD & TDB & B\textsuperscript{d} \\
3425138463244391680 & ALS~8814 & \tablecitealp{2025arXiv250523151A} & ED 1\textsuperscript{g} & 40 & 4.005 & HJD & UTC & H\textsuperscript{f} \\
3425577610762832384 & G3425 & \tablecitealp{2024NatAs...8.1583W} & S1 (blue) & 30 & 0.37 & BJD & TCB\textsuperscript{*} & B \\
 &  & \tablecitealp{2024NatAs...8.1583W} & S1 (red) & 30 & 0.47 & BJD & TCB\textsuperscript{*} & B \\
3430457002856349952 & BG~Gem & \tablecitealp{2002AJ....124.1054K} & 2 & 187 & 30 & HJD & UTC & H \\
 &  & \tablecitealp{2000AJ....119..890B} & 5 & 45 & 15 & HJD & TCB\textsuperscript{*} & B\textsuperscript{d} \\
4318465066420528000 & Gaia~BH3 & \tablecitealp{2024A&A...686L...2G} & C.1 & 4 & 0.2 & BJD & UTC & B \\
4373465352415301632 & Gaia~BH1 & \tablecitealp{2024PASP..136a4202N} & 3 & 128 & 0.057 & HJD & UTC & H \\
 &  & \tablecitealp{2023MNRAS.518.1057E} & D.1 & 2 & 4.8 & HJD & UTC & H \\
 &  & \tablecitealp{2023AJ....166....6C} & 2 & 9 & 1 & BJD\textsuperscript{*} & TCB\textsuperscript{*} & H \\
4657679968549413376 & VFTS~243 & \tablecitealp{2017A&A...598A..84A} & E.2 & 51 & 2.7 & HJD & TCB\textsuperscript{*} & H\textsuperscript{f} \\
5870569352746779008 & Gaia~BH2 & \tablecitealp{2023MNRAS.521.4323E} & 1 & 48 & 0.03 & HJD & UTC & B\textsuperscript{f} \\
5881100234598293248 & HD~130298 & \tablecitealp{2022A&A...664A.159M} & CDS & 12 & 1.495 & HJD & TCB\textsuperscript{*} & H \\
6649357561810851328 & HR~6819 & \tablecitealp{2020A&A...641A..43B} & A.1 & 63 & 4.5 & HJD & TCB\textsuperscript{*} & B \\

    \enddata

    \tablecomments{Time, Scale, and RV frame columns list the conventions of the original measurements before conversion to BJD$_{\rm TCB}$ and the barycentric reference frame. An asterisk marks an assumed time reference position or time scale. The blue and red RVs for G3425 are used in separate fits.}
    \tablenotetext{a}{Number of retained ground-based RV measurements.}
    \tablenotetext{b}{H = heliocentric, B = barycentric.}
    \tablenotetext{c}{Relative RVs.}
    \tablenotetext{d}{RV reference frame assumed, without direct confirmation in the dataset.}
    \tablenotetext{e}{Topocentric times.}
    \tablenotetext{f}{RV reference frame inferred from instrument or data reduction documentation.}
    \tablenotetext{g}{Extended Data Table 1.}
\end{deluxetable}
\clearpage
\end{landscape}

When a ground-based study reported velocities for both stars, we selected those of the component designated as the primary in our fit. For MWC~656, we used the He~I absorption-line velocities measured for the Be star by \citet{2023A&A...677L...9J,2026A&A...708A.187M}. For HR~6819, we used the RVs of the stripped B-type primary from \citet{2020A&A...641A..43B}. For V723~Mon and J0412, the RVs reported by \citet{2021MNRAS.504.2577J} and \citet{2022MNRAS.516.5945J}, respectively, trace the orbital motion of the giants, which have been identified as stripped stars \citep{2022MNRAS.512.5620E}. For BG~Gem, we used the absorption-line RVs of the visible K-type star rather than the emission-line RVs associated with the accretion disk \citep{2000AJ....119..890B,2002AJ....124.1054K}. The ALS~8814 RVs came from \citet{2025arXiv250523151A}. For G3425, we retained the RVs from the blue and red bands of LAMOST \citep{2024NatAs...8.1583W} and fitted each band separately with the same \emph{Gaia} data.

Two of the adopted data sets have relative RV zero points. For MWC~656, the RVs of the He~I lines in Table~A.1 of \citet{2023A&A...677L...9J} have an arbitrary zero point. We combine these RVs with the absolute He~I RVs of the Be star reported in Table~D.1 of \citet{2026A&A...708A.187M}. The RVs of the companion in the latter study are also relative measurements but are not included in our fits. For J0521, the TRES measurements published in supplementary Table~S2 of \citet{2019Sci...366..637T} are relative RVs. Instead of using the APOGEE measurements listed in the same table, we retrieve the corresponding measurements from SDSS DR17 \citep{2022ApJS..259...35A}, which provides a more recent reduction of the APOGEE spectra. We adopt the \texttt{VHELIO} and \texttt{VRELERR} columns as the absolute RVs and their uncertainties, respectively. Despite its name, the \texttt{VHELIO} column contains barycentric rather than heliocentric RVs, as noted in the SDSS DR17 documentation.\footnote{\url{https://www.sdss4.org/dr17/irspec/use-radial-velocities/}} For each of these two binaries, we introduce an additional velocity offset when fitting the relative and absolute RV measurements together.

Several studies of \emph{Gaia} BH1 report RVs obtained from overlapping sets of spectroscopic observations. Some of the measurements published by \citet{2023MNRAS.518.1057E} are also included in the data set of \citet{2024PASP..136a4202N}. To avoid counting the same observations more than once, we first retained all 128 RV measurements from Table~3 of \citet{2024PASP..136a4202N}, then added the measurements from Table~D.1 of \citet{2023MNRAS.518.1057E} and Table~2 of \citet{2023AJ....166....6C}. Measurements from different data sets were treated as duplicates if they were obtained with the same instrument and their Julian dates differed by less than 0.05~days. Of the 41 measurements in \citet{2023MNRAS.518.1057E}, 39 were identified as duplicates, leaving two additional measurements. We also excluded two of the 11 measurements from \citet{2023AJ....166....6C}. The combined sample contains 139 ground-based RV measurements for \emph{Gaia} BH1. The two ground-based RV data sets for BG~Gem were obtained with the same instrument \citep{2000AJ....119..890B,2002AJ....124.1054K}. We compared the reported Julian dates across the two tables and found no pairs separated by less than 0.05~days.

We generally adopt the RV uncertainties reported in the original studies and exclude entries without an RV measurement or an associated uncertainty. For example, four entries in Table~8 of \citet{2021MNRAS.504.2577J} lack both RVs and their uncertainties and are excluded from our analysis of V723~Mon. An exception is BG~Gem, for which neither of the published RV tables provides uncertainties for individual measurements. Instead, \citet{2000AJ....119..890B} and \citet{2002AJ....124.1054K} report typical uncertainties of 15 and 30~km\,s$^{-1}$, respectively, for their absorption-line RV measurements. We assign these uncertainties to all absorption-line RV measurements from the respective studies. For ALS~8814, the RV measurements of \citet{2025arXiv250523151A} are reported with asymmetric uncertainties. We adopt a symmetric uncertainty given by $\sigma_{\rm RV}=\sqrt{\frac{\sigma_{-}^{2}+\sigma_{+}^{2}}{2}}$, where $\sigma_{-}$ and $\sigma_{+}$ are the magnitudes of the lower and upper uncertainties, respectively.

To combine the ground-based measurements with those from \emph{Gaia}, we adopt the Solar System barycentric reference frame, allowing an arbitrary constant zero point for the relative RVs. For datasets without an explicit specification of the RV reference frame, we infer the likely convention from the relevant data reduction procedures. For the STELLA RVs of V723~Mon reported by \citet{2021MNRAS.504.2577J}, we adopt a barycentric reference frame based on the convention described by \citet{2020A&A...644A.104S} for observations obtained with the same instrument.
We assume a barycentric reference frame for the other RVs adopted from \citet{2021MNRAS.504.2577J}. For \emph{Gaia} BH2, \citet{2023MNRAS.521.4323E} obtained most of their RV measurements with FEROS and reduced the spectra using the CERES pipeline \citep{2017PASP..129c4002B}, which incorporates barycentric velocity corrections.
We therefore assumed the same convention for all their RVs. For VFTS~243, we treat the RVs from \citet{2017A&A...598A..84A} as heliocentric, following the data reduction convention documented for the VLT-FLAMES Tarantula Survey \citep{2011A&A...530A.108E}.
For J0412, the RVs in Table~2 of \citet{2022MNRAS.516.5945J} were obtained with APOGEE, HIRES, and PEPSI. The APOGEE measurements are barycentric according to the survey documentation, and we assumed the same reference frame for the other measurements in that table.

The original RV reference frame of the ALS~8814 measurements in Extended Data Table~1 of \citet{2025arXiv250523151A} is not explicitly specified. Since most of the spectra used in that study were obtained with LAMOST, whose standard wavelength calibration includes a heliocentric correction \citep{2015RAA....15.1095L}, we treat these RVs as heliocentric.
We assumed a barycentric frame for the BG~Gem RVs of \citet{2000AJ....119..890B}. The difference between heliocentric and barycentric RVs due to the barycentric motion of the Sun is of order 10~m/s \citep{2019MNRAS.487.1082C},
well below the RV measurement uncertainties.
For the relative TRES RVs of J0521 from \citet{2019Sci...366..637T}, we adopted a barycentric frame and fitted a free zero point.

We converted all observation times to BJD (TCB) using the conventions in Table~\ref{tab:gnd_rv}. For J0521, the APOGEE and TRES data required separate checks. For the three APOGEE visits, a comparison between the epochs in supplementary Table~S2 of \citet{2019Sci...366..637T} and those in SDSS DR17 supports interpreting the time as topocentric JD in TAI. The corresponding heliocentric epochs on the TAI scale agree with the published epochs to within approximately one second, whereas the UTC and TDB interpretations result in systematic differences of approximately 30 seconds. For the TRES observations, comparisons between the epochs reported in the preprint and the published version of \citet{2019Sci...366..637T} support interpreting the published observation times as HJD UTC.

We assumed TCB for the \emph{Gaia} BH1 RVs from Table~2 of \citet{2023AJ....166....6C}, the V723~Mon RVs from Table~7 of \citet{2021MNRAS.504.2577J}, both bands of G3425 RVs from \citet{2024NatAs...8.1583W}, the BG~Gem RVs from \citet{2000AJ....119..890B}, the VFTS~243 RVs from \citet{2017A&A...598A..84A}, the HD~130298 RVs from \citet{2022A&A...664A.159M}, and the HR~6819 RVs from \citet{2020A&A...641A..43B}. For the \emph{Gaia} BH1 measurements of \citet{2023AJ....166....6C}, whose observation times are labeled only as JD, we also assumed that they refer to barycentric times.

\section{Results\label{sect:results}}

Depending on the observations available for each target, we fitted a five-parameter astrometric model (\texttt{5p}), an RV-only orbital model (\texttt{rv}), an astrometry-only orbital model (\texttt{ast}), and a joint astrometric and RV orbital model (\texttt{ast+rv}). For \texttt{ast} and \texttt{ast+rv} models, the subscripts ``d'' and ``l'' denote the dark- and luminous-companion assumptions, respectively. The forward models, likelihood, prior distributions, sampling procedure, and dynamical mass inference are described in Appendix~\ref{appx:orb_fit}.

We flagged poorly constrained orbital solutions after examining the fitted orbits, residuals, posterior distributions, and sampling convergence. Parameters whose posterior distributions remain similar to their adopted priors are marked with a dagger, indicating that the observations provide little additional constraint on those parameters.

\subsection{Pipeline verification\label{sect:verification}}

We checked the fitted mass functions against published values of \emph{Gaia} BH1, BH2, and BH3. For \emph{Gaia} BH1 and BH2, we performed RV-only fits and obtained spectroscopic mass functions of $3.922\pm0.007\,M_\odot$ and $1.331\pm0.008\,M_\odot$, respectively, compared with published values of $3.9358\pm0.0002\,M_\odot$ \citep{2024PASP..136a4202N} and $1.331\pm0.008\,M_\odot$ \citep{2023MNRAS.521.4323E}. For \emph{Gaia} BH3, we jointly fitted the pre-release epoch astrometry and RVs published by \citet{2024A&A...686L...2G}. The resulting mass function of $31.62^{+0.47}_{-0.46}\,M_\odot$ agrees well with their value of $31.23\pm0.81\,M_\odot$.

\begin{deluxetable}{ll|cccccc}
    \tabletypesize{\small}
    \tablewidth{0pt}
    \tablecaption{Spectroscopic orbital solutions.\label{tab:rv_solutions}}
    \tablehead{Alias & Model & $P$ (d) & $e$ & $K_1$ (km/s) & $f_{M,\rm RV}$ ($M_\odot$) & $\text{max}\hat{R}$ & Flag}

    \tablecolumns{8}
    \startdata
    \emph{Gaia}~BH1 & \texttt{rv} & $185.348^{+0.013}_{-0.013}$ & $0.43265^{+0.00050}_{-0.00049}$ & $65.319^{+0.038}_{-0.036}$ & $3.9219^{+0.0069}_{-0.0067}$ & $1.001$ & --- \\
\emph{Gaia}~BH2 & \texttt{rv} & $1276.1^{+1.9}_{-1.9}$ & $0.51742^{+0.00097}_{-0.00098}$ & $25.231^{+0.036}_{-0.035}$ & $1.3308^{+0.0081}_{-0.0078}$ & $1.002$ & --- \\
\emph{Gaia}~BH3 & \texttt{rv} & $4334^{+55}_{-52}$ & $0.743^{+0.010}_{-0.009}$ & $57.1^{+1.2}_{-1.0}$ & $25.08^{+0.65}_{-0.61}$ & $1.002$ & --- \\
G3425 & \texttt{rvb} & $880.53^{+0.97}_{-0.97}$ & $0.0480^{+0.0049}_{-0.0048}$ & $23.202^{+0.092}_{-0.093}$ & $1.136^{+0.013}_{-0.013}$ & $1.002$ & --- \\
G3425 & \texttt{rvr} & $878.4^{+1.4}_{-1.5}$ & $0.0545^{+0.0069}_{-0.0064}$ & $22.86^{+0.11}_{-0.11}$ & $1.082^{+0.015}_{-0.015}$ & $1.003$ & --- \\
BG~Gem & \texttt{rv} & $91.639^{+0.011}_{-0.011}$ & $0.044^{+0.031}_{-0.028}$ & $72.8^{+2.2}_{-2.2}$ & $3.65^{+0.35}_{-0.32}$ & $1.002$ & --- \\
V723~Mon & \texttt{rv} & $59.93900^{+0.00041}_{-0.00041}$ & $0.0155^{+0.0011}_{-0.0011}$ & $65.498^{+0.070}_{-0.073}$ & $1.7444^{+0.0056}_{-0.0058}$ & $1.001$ & --- \\
J0521 & \texttt{rv} & $83.1368^{+0.0088}_{-0.0091}$ & $0.0044^{+0.0027}_{-0.0026}$ & $44.67^{+0.11}_{-0.11}$ & $0.7679^{+0.0057}_{-0.0058}$ & $1.002$ & --- \\
J0412 & \texttt{rv} & $81.157^{+0.017}_{-0.017}$ & $0.011^{+0.012}_{-0.008}$ & $39.70^{+0.62}_{-0.64}$ & $0.526^{+0.025}_{-0.025}$ & $1.005$ & --- \\
MWC~656 & \texttt{rv} & $59.04^{+0.09}_{-0.10}$ & $0.090^{+0.077}_{-0.060}$ & $14.0^{+2.0}_{-2.0}$ & $0.0165^{+0.0082}_{-0.0061}$ & $1.003$ & --- \\
HR~6819 & \texttt{rv} & $40.3391^{+0.0057}_{-0.0057}$ & $0.022^{+0.016}_{-0.014}$ & $60.59^{+0.95}_{-0.94}$ & $0.929^{+0.044}_{-0.042}$ & $1.005$ & --- \\
ALS~8814 & \texttt{rv} & $176.50^{+0.11}_{-0.11}$ & $0.240^{+0.021}_{-0.021}$ & $50.0^{+1.3}_{-1.3}$ & $2.09^{+0.15}_{-0.14}$ & $1.001$ & --- \\
BE~Lyn & \texttt{rv} & $5740^{+220}_{-160}$ & $0.950^{+0.021}_{-0.020}$ & $25^{+21}_{-9}$ & $0.28^{+0.55}_{-0.18}$ & $1.008$ & P \\
VFTS~243 & \texttt{rv} & $10.40345^{+0.00038}_{-0.00037}$ & $0.022^{+0.018}_{-0.015}$ & $82.7^{+1.7}_{-1.7}$ & $0.609^{+0.037}_{-0.036}$ & $1.003$ & --- \\
HD~130298 & \texttt{rv} & $14.63^{+0.10}_{-0.52}$ & $0.465^{+0.089}_{-0.089}$ & $57^{+27}_{-55}$ & $0.19^{+0.40}_{-0.19}$ & $1.292$ & P \\

    \enddata

    \tablecomments{Posterior medians and central 68\% credible intervals. The labels b and r denote the blue and red RV channels of G3425. The $\text{max}\hat{R}$ column gives the largest $\hat{R}$ among the monitored parameters for each fit. We considered the chains converged when $\text{max}\hat{R}<1.01$. Flag ``P'' indicates a poorly constrained orbital solution.}
\end{deluxetable}

\clearpage
\begin{landscape}
\makeatletter
\let\LS@rot\DRfourLandscapeRotate
\makeatother
\begingroup
\normalsize
\setlength{\tabcolsep}{3pt}
\renewcommand{\arraystretch}{1.25}
\setlength{\LTleft}{0pt}
\setlength{\LTright}{0pt}
\setlength{\LTcapwidth}{\linewidth}
\begin{longtable}{@{\extracolsep{\fill}}cc|cccccccc}
    \caption{Astrometric and joint orbital solutions.}\label{tab:ast_sol}\\
    \hline\hline
    Alias & Model & $P$ (d) & $e$ & $\cos i$ & $\varpi$ (mas) & $a_0$ (mas) & $f_M$ ($M_\odot$) & $\text{max}\hat{R}$ & Flag \\
    \hline
    \endfirsthead
    \multicolumn{10}{c}{\tablename~\thetable\ (continued)}\\
    \hline\hline
    Alias & Model & $P$ (d) & $e$ & $\cos i$ & $\varpi$ (mas) & $a_0$ (mas) & $f_M$ ($M_\odot$) & $\text{max}\hat{R}$ & Flag \\
    \hline
    \endhead
    \hline
    \multicolumn{10}{r}{\textit{Continued on next page}}\\
    \endfoot
    \hline
    \endlastfoot
    \emph{Gaia}~BH1 & $\texttt{ast}_{\rm d}$ & $185.22^{+0.20}_{-0.20}$ & $0.491^{+0.065}_{-0.062}$ & $-0.605^{+0.045}_{-0.044}$ & $2.053^{+0.020}_{-0.020}$ & $2.72^{+0.17}_{-0.13}$ & $9.1^{+1.9}_{-1.3}$ & $1.003$ & --- \\*
\emph{Gaia}~BH1 & $\texttt{ast+rv}_{\rm d}$ & $185.348^{+0.012}_{-0.012}$ & $0.43266^{+0.00049}_{-0.00050}$ & $-0.5971^{+0.0080}_{-0.0080}$ & $2.050^{+0.019}_{-0.019}$ & $2.565^{+0.018}_{-0.018}$ & $7.60^{+0.17}_{-0.17}$ & $1.001$ & --- \\
\emph{Gaia}~BH2 & $\texttt{ast}_{\rm d}$ & $1277.72^{+0.62}_{-0.64}$ & $0.5180^{+0.0022}_{-0.0023}$ & $0.8239^{+0.0024}_{-0.0023}$ & $0.7840^{+0.0067}_{-0.0066}$ & $3.6810^{+0.0079}_{-0.0082}$ & $8.45^{+0.24}_{-0.23}$ & $1.001$ & --- \\*
\emph{Gaia}~BH2 & $\texttt{ast+rv}_{\rm d}$ & $1276.65^{+0.37}_{-0.37}$ & $0.51740^{+0.00076}_{-0.00072}$ & $0.8299^{+0.0017}_{-0.0017}$ & $0.8060^{+0.0042}_{-0.0040}$ & $3.6646^{+0.0051}_{-0.0052}$ & $7.69^{+0.10}_{-0.10}$ & $1.001$ & --- \\
\emph{Gaia}~BH3 & $\texttt{ast}_{\rm d}$ & $4220^{+110}_{-100}$ & $0.7297^{+0.0054}_{-0.0052}$ & $-0.3504^{+0.0019}_{-0.0019}$ & $1.660^{+0.012}_{-0.012}$ & $27.30^{+0.58}_{-0.53}$ & $33.33^{+0.84}_{-0.80}$ & $1.002$ & --- \\*
\emph{Gaia}~BH3 & $\texttt{ast+rv}_{\rm d}$ & $4309^{+40}_{-51}$ & $0.7340^{+0.0021}_{-0.0026}$ & $-0.3506^{+0.0015}_{-0.0015}$ & $1.684^{+0.010}_{-0.010}$ & $27.71^{+0.20}_{-0.25}$ & $32.03^{+0.58}_{-0.53}$ & $1.001$ & --- \\
G3425 & $\texttt{ast}_{\rm d}$ & $880.7^{+2.6}_{-2.5}$ & $0.055^{+0.017}_{-0.017}$ & $0.1769^{+0.0068}_{-0.0067}$ & $0.6256^{+0.0080}_{-0.0081}$ & $1.048^{+0.011}_{-0.011}$ & $0.808^{+0.035}_{-0.033}$ & $1.001$ & --- \\*
G3425 & $\texttt{ast+rvb}_{\rm d}$ & $880.68^{+0.79}_{-0.79}$ & $0.0490^{+0.0050}_{-0.0047}$ & $0.1790^{+0.0058}_{-0.0061}$ & $0.5763^{+0.0057}_{-0.0055}$ & $1.0890^{+0.0097}_{-0.0097}$ & $1.162^{+0.014}_{-0.017}$ & $1.002$ & --- \\*
G3425 & $\texttt{ast+rvr}_{\rm d}$ & $880.2^{+1.2}_{-1.2}$ & $0.0575^{+0.0066}_{-0.0062}$ & $0.1761^{+0.0060}_{-0.0060}$ & $0.5860^{+0.0059}_{-0.0057}$ & $1.0845^{+0.0097}_{-0.0097}$ & $1.093^{+0.016}_{-0.019}$ & $1.001$ & --- \\
BG~Gem & $\texttt{ast}_{\rm d}$ & $91.38^{+0.31}_{-0.32}$ & $0.102^{+0.089}_{-0.069}$ & $-0.120^{+0.088}_{-0.097}$ & $0.162^{+0.011}_{-0.011}$ & $0.115^{+0.014}_{-0.014}$ & $5.7^{+3.1}_{-2.1}$ & $1.002$ & --- \\*
BG~Gem & $\texttt{ast+rv}_{\rm d}$ & $91.639^{+0.011}_{-0.010}$ & $0.051^{+0.029}_{-0.028}$ & $-0.142^{+0.090}_{-0.091}$ & $0.1657^{+0.0094}_{-0.0097}$ & $0.1037^{+0.0060}_{-0.0059}$ & $3.90^{+0.40}_{-0.36}$ & $1.003$ & --- \\*
BG~Gem & $\texttt{ast+rv}_{\rm d}^{\rm G}$ & $91.607^{+0.077}_{-0.077}$ & $0.045^{+0.035}_{-0.029}$ & $-0.170^{+0.085}_{-0.086}$ & $0.1621^{+0.0090}_{-0.0093}$ & $0.1083^{+0.0063}_{-0.0060}$ & $4.74^{+0.63}_{-0.50}$ & $1.002$ & --- \\*
BG~Gem & $\texttt{ast}_{\rm l}$ & $91.38^{+0.31}_{-0.32}$ & $0.100^{+0.086}_{-0.067}$ & $-0.121^{+0.087}_{-0.097}$ & $0.161^{+0.011}_{-0.011}$ & $0.114^{+0.014}_{-0.014}$ & $5.6^{+3.1}_{-2.1}$ & $1.002$ & P \\*
BG~Gem & $\texttt{ast+rv}_{\rm l}$ & $91.639^{+0.011}_{-0.010}$ & $0.050^{+0.029}_{-0.028}$ & $-0.16^{+0.10}_{-0.11}$ & $0.1669^{+0.0098}_{-0.0097}$ & $0.0978^{+0.0071}_{-0.0081}$ & $3.26^{+0.57}_{-0.71}$ & $1.001$ & --- \\*
BG~Gem & $\texttt{ast+rv}_{\rm l}^{\rm G}$ & $91.612^{+0.079}_{-0.080}$ & $0.046^{+0.037}_{-0.030}$ & $-0.19^{+0.10}_{-0.10}$ & $0.1637^{+0.0096}_{-0.0097}$ & $0.1017^{+0.0078}_{-0.0088}$ & $3.89^{+0.82}_{-0.93}$ & $1.001$ & --- \\
V723~Mon & $\texttt{ast}_{\rm d}$ & $59.889^{+0.049}_{-0.050}$ & $0.055^{+0.054}_{-0.038}$ & $0.311^{+0.048}_{-0.049}$ & $2.170^{+0.015}_{-0.014}$ & $0.391^{+0.015}_{-0.015}$ & $0.218^{+0.027}_{-0.025}$ & $1.001$ & --- \\*
V723~Mon & $\texttt{ast+rv}_{\rm d}$ & $59.93899^{+0.00040}_{-0.00040}$ & $0.0156^{+0.0011}_{-0.0011}$ & $0.105^{+0.024}_{-0.025}$ & $2.000^{+0.017}_{-0.017}$ & $0.7255^{+0.0065}_{-0.0064}$ & $1.770^{+0.016}_{-0.013}$ & $1.001$ & --- \\*
V723~Mon & $\texttt{ast}_{\rm l}$ & $59.890^{+0.049}_{-0.049}$ & $0.055^{+0.055}_{-0.038}$ & $0.309^{+0.048}_{-0.046}$ & $2.170^{+0.015}_{-0.015}$ & $0.391^{+0.015}_{-0.015}$ & $0.218^{+0.027}_{-0.025}$ & $1.002$ & P \\*
V723~Mon & $\texttt{ast+rv}_{\rm l}$ & $59.93898^{+0.00040}_{-0.00040}$ & $0.0155^{+0.0011}_{-0.0011}$ & $0.302^{+0.049}_{-0.047}$ & $2.171^{+0.015}_{-0.014}$ & $0.389^{+0.014}_{-0.015}$ & $0.213^{+0.026}_{-0.024}$ & $1.001$ & --- \\
J0521 & $\texttt{ast}_{\rm d}$ & $82.91^{+0.15}_{-0.15}$ & $0.057^{+0.059}_{-0.040}$ & $-0.228^{+0.059}_{-0.062}$ & $0.3417^{+0.0078}_{-0.0081}$ & $0.1293^{+0.0060}_{-0.0060}$ & $1.05^{+0.18}_{-0.16}$ & $1.002$ & --- \\*
J0521 & $\texttt{ast+rv}_{\rm d}$ & $83.1361^{+0.0086}_{-0.0096}$ & $0.0043^{+0.0027}_{-0.0026}$ & $-0.261^{+0.058}_{-0.056}$ & $0.3524^{+0.0067}_{-0.0067}$ & $0.1248^{+0.0027}_{-0.0026}$ & $0.854^{+0.047}_{-0.036}$ & $1.002$ & --- \\*
J0521 & $\texttt{ast}_{\rm l}$ & $82.91^{+0.15}_{-0.15}$ & $0.058^{+0.062}_{-0.041}$ & $-0.229^{+0.058}_{-0.058}$ & $0.3415^{+0.0080}_{-0.0078}$ & $0.1294^{+0.0061}_{-0.0060}$ & $1.06^{+0.18}_{-0.16}$ & $1.002$ & --- \\*
J0521 & $\texttt{ast+rv}_{\rm l}$ & $83.1362^{+0.0085}_{-0.0093}$ & $0.0043^{+0.0026}_{-0.0025}$ & $-0.274^{+0.061}_{-0.058}$ & $0.3540^{+0.0068}_{-0.0069}$ & $0.1225^{+0.0031}_{-0.0035}$ & $0.802^{+0.057}_{-0.065}$ & $1.001$ & --- \\
J0412 & $\texttt{ast}_{\rm d}$ & $81.21^{+0.15}_{-0.15}$ & $0.064^{+0.067}_{-0.044}$ & $0.70^{+0.15}_{-0.13}$ & $0.1960^{+0.0082}_{-0.0086}$ & $0.0666^{+0.0093}_{-0.0089}$ & $0.79^{+0.42}_{-0.29}$ & $1.002$ & --- \\*
J0412 & $\texttt{ast+rv}_{\rm d}$ & $81.158^{+0.017}_{-0.016}$ & $0.010^{+0.012}_{-0.007}$ & $0.615^{+0.046}_{-0.053}$ & $0.1946^{+0.0080}_{-0.0079}$ & $0.0731^{+0.0038}_{-0.0036}$ & $1.07^{+0.17}_{-0.15}$ & $1.001$ & --- \\*
J0412 & $\texttt{ast}_{\rm l}$ & $81.21^{+0.15}_{-0.15}$ & $0.064^{+0.067}_{-0.045}$ & $0.70^{+0.14}_{-0.12}$ & $0.1962^{+0.0082}_{-0.0088}$ & $0.0668^{+0.0091}_{-0.0090}$ & $0.81^{+0.40}_{-0.29}$ & $1.003$ & P \\*
J0412 & $\texttt{ast+rv}_{\rm l}$ & $81.158^{+0.016}_{-0.016}$ & $0.010^{+0.012}_{-0.007}$ & $0.792^{+0.093}_{-0.072}$ & $0.1972^{+0.0080}_{-0.0082}$ & $0.0612^{+0.0052}_{-0.0057}$ & $0.61^{+0.18}_{-0.16}$ & $1.002$ & --- \\
MWC~656 & $\texttt{ast}_{\rm d}$ & $60.0^{+1.9}_{-2.7}$ & $0.102^{+0.086}_{-0.068}$ & $0.21^{+0.49}_{-0.55}$ & $0.463^{+0.010}_{-0.010}$ & $0.025^{+0.010}_{-0.010}$ & $0.0055^{+0.0100}_{-0.0045}$ & $1.037$ & P \\*
MWC~656 & $\texttt{ast+rv}_{\rm d}$ & $59.092^{+0.080}_{-0.087}$ & $0.096^{+0.080}_{-0.062}$ & $-0.04^{+0.24}_{-0.24}$ & $0.464^{+0.010}_{-0.010}$ & $0.0337^{+0.0044}_{-0.0045}$ & $0.0146^{+0.0065}_{-0.0050}$ & $1.001$ & --- \\*
MWC~656 & $\texttt{ast}_{\rm l}$ & $60.1^{+1.8}_{-2.8}$ & $0.102^{+0.086}_{-0.066}$ & $0.21^{+0.50}_{-0.60}$ & $0.463^{+0.010}_{-0.010}$ & $0.021^{+0.011}_{-0.013}$ & $0.0036^{+0.0091}_{-0.0034}$ & $1.019$ & P \\*
MWC~656 & $\texttt{ast+rv}_{\rm l}$ & $59.074^{+0.076}_{-0.088}$ & $0.093^{+0.079}_{-0.060}$ & $-0.07^{+0.43}_{-0.43}$ & $0.4640^{+0.0100}_{-0.0099}$ & $0.0220^{+0.0072}_{-0.0076}$ & $0.0041^{+0.0055}_{-0.0030}$ & $1.002$ & --- \\
HR~6819 & $\texttt{ast}_{\rm d}$ & $40.631^{+0.036}_{-0.038}$ & $0.51^{+0.09}_{-0.10}$ & $0.629^{+0.091}_{-0.086}$ & $2.547^{+0.064}_{-0.067}$ & $0.96^{+0.13}_{-0.12}$ & $4.4^{+2.2}_{-1.5}$ & $1.002$ & --- \\*
HR~6819 & $\texttt{ast+rv}_{\rm d}$ & $41.22^{+0.97}_{-0.88}$ & $0.030^{+0.032}_{-0.020}$ & $-0.07^{+0.60}_{-0.21}$ & $2.54^{+0.10}_{-0.08}$ & $0.59^{+0.11}_{-0.03}$ & $0.97^{+0.54}_{-0.11}$ & $2.410$ & P \\*
HR~6819 & $\texttt{ast}_{\rm l}$ & $40.631^{+0.036}_{-0.039}$ & $0.50^{+0.09}_{-0.11}$ & $0.633^{+0.095}_{-0.088}$ & $2.547^{+0.064}_{-0.066}$ & $0.95^{+0.13}_{-0.12}$ & $4.2^{+2.0}_{-1.4}$ & $1.003$ & P \\*
HR~6819 & $\texttt{ast+rv}_{\rm l}$ & $41.23^{+0.01}_{-0.88}$ & $0.030^{+0.023}_{-0.019}$ & $-0.4^{+1.2}_{-0.4}$ & $2.58^{+0.10}_{-0.09}$ & $0.456^{+0.098}_{-0.072}$ & $0.45^{+0.31}_{-0.19}$ & $1.531$ & P \\
ALS~8814 & $\texttt{ast}_{\rm d}$ & $182.00^{+0.64}_{-0.64}$ & $0.48^{+0.11}_{-0.11}$ & $0.173^{+0.061}_{-0.060}$ & $0.11^{+0.12}_{-0.07}$ & $5.01^{+0.75}_{-0.65}$ & $(0.04^{+1.56}_{-0.04})\times10^{7}$ & $1.003$ & P \\*
ALS~8814 & $\texttt{ast+rv}_{\rm d}$ & $176.53^{+0.11}_{-0.11}$ & $0.244^{+0.021}_{-0.021}$ & $0.98^{+0.01}_{-1.96}$ & $0.25^{+0.12}_{-0.11}$ & $1.23^{+0.19}_{-0.20}$ & $500^{+2200}_{-400}$ & $1.528$ & P \\*
ALS~8814 & $\texttt{ast}_{\rm l}$ & $181.99^{+0.63}_{-0.65}$ & $0.44^{+0.10}_{-0.10}$ & $0.177^{+0.065}_{-0.063}$ & $0.10^{+0.12}_{-0.07}$ & $4.56^{+0.59}_{-0.54}$ & $(0.03^{+1.28}_{-0.03})\times10^{7}$ & $1.002$ & P \\*
ALS~8814 & $\texttt{ast+rv}_{\rm l}$ & $176.52^{+0.11}_{-0.11}$ & $0.242^{+0.021}_{-0.020}$ & $0.0^{+1.0}_{-1.0}$ & $0.25^{+0.12}_{-0.10}$ & $1.17^{+0.20}_{-0.22}$ & $400^{+1900}_{-300}$ & $1.733$ & P \\
BE~Lyn & $\texttt{ast}_{\rm d}$ & $5810^{+200}_{-190}$ & $0.935^{+0.043}_{-0.071}$ & $-0.01^{+0.65}_{-0.58}$ & $3.953^{+0.012}_{-0.013}$ & $0.08^{+0.21}_{-0.06}$ & $(0.03^{+1.56}_{-0.03})\times10^{-6}$ & $1.189$ & P \\*
BE~Lyn & $\texttt{ast+rv}_{\rm d}$ & $5804^{+3}_{-272}$ & $0.99996^{+0.00004}_{-0.00020}$ & $0.002^{+0.014}_{-0.008}$ & $3.9535^{+0.0021}_{-0.0027}$ & $0.8^{+2.2}_{-0.7}$ & $0.0001^{+0.0017}_{-0.0001}$ & $3.791$ & P \\
VFTS~243 & $\texttt{ast}_{\rm d}$ & $10.19^{+0.58}_{-0.24}$ & $0.078^{+0.081}_{-0.054}$ & $0.04^{+0.29}_{-0.25}$ & $0.008^{+0.011}_{-0.006}$ & $0.115^{+0.035}_{-0.036}$ & $(0.03^{+1.55}_{-0.03})\times10^{8}$ & $2.385$ & P \\*
VFTS~243 & $\texttt{ast+rv}_{\rm d}$ & $10.40344^{+0.00036}_{-0.00037}$ & $0.022^{+0.018}_{-0.014}$ & $0.8^{+0.2}_{-1.5}$ & $0.0124^{+0.0098}_{-0.0067}$ & $0.003^{+0.045}_{-0.002}$ & $17.8^{+2.85\times10^{4}}_{-17}$ & $1.073$ & P \\
HD~130298 & $\texttt{ast}_{\rm d}$ & $14.91^{+0.02}_{-0.26}$ & $0.46^{+0.10}_{-0.10}$ & $-0.62^{+0.61}_{-0.27}$ & $0.336^{+0.013}_{-0.011}$ & $0.038^{+0.011}_{-0.009}$ & $0.87^{+0.95}_{-0.49}$ & $1.561$ & P \\*
HD~130298 & $\texttt{ast+rv}_{\rm d}$ & $14.633^{+0.281}_{-0.003}$ & $0.473^{+0.084}_{-0.090}$ & $-0.47^{+0.49}_{-0.47}$ & $0.339^{+0.011}_{-0.011}$ & $0.0354^{+0.0070}_{-0.0080}$ & $0.70^{+0.50}_{-0.37}$ & $1.584$ & P \\

\end{longtable}
\tablecomments{Values are posterior medians and central 68\% credible intervals. The subscripts d and l indicate dark and luminous models, respectively. The subscripts b and r identify the blue and red RV channels. The superscript G denotes the joint fit using only \emph{Gaia} DR4 epoch astrometry and epoch RVs for BG~Gem. The $\text{max}\hat{R}$ column gives the largest $\hat{R}$ among the monitored parameters for each fit. We considered the chains converged when $\text{max}\hat{R}<1.01$. Flag ``P'' indicates a poorly constrained orbital solution. Parameters marked with a dagger ($\dagger$) have posterior distributions similar to their priors.}
\endgroup
\newpage
\end{landscape}

\subsection{Orbital solutions under the dark-companion assumption\label{sect:dark_comp}}

\begin{figure}[!h]
    \centering
    \includegraphics[width=\textwidth]{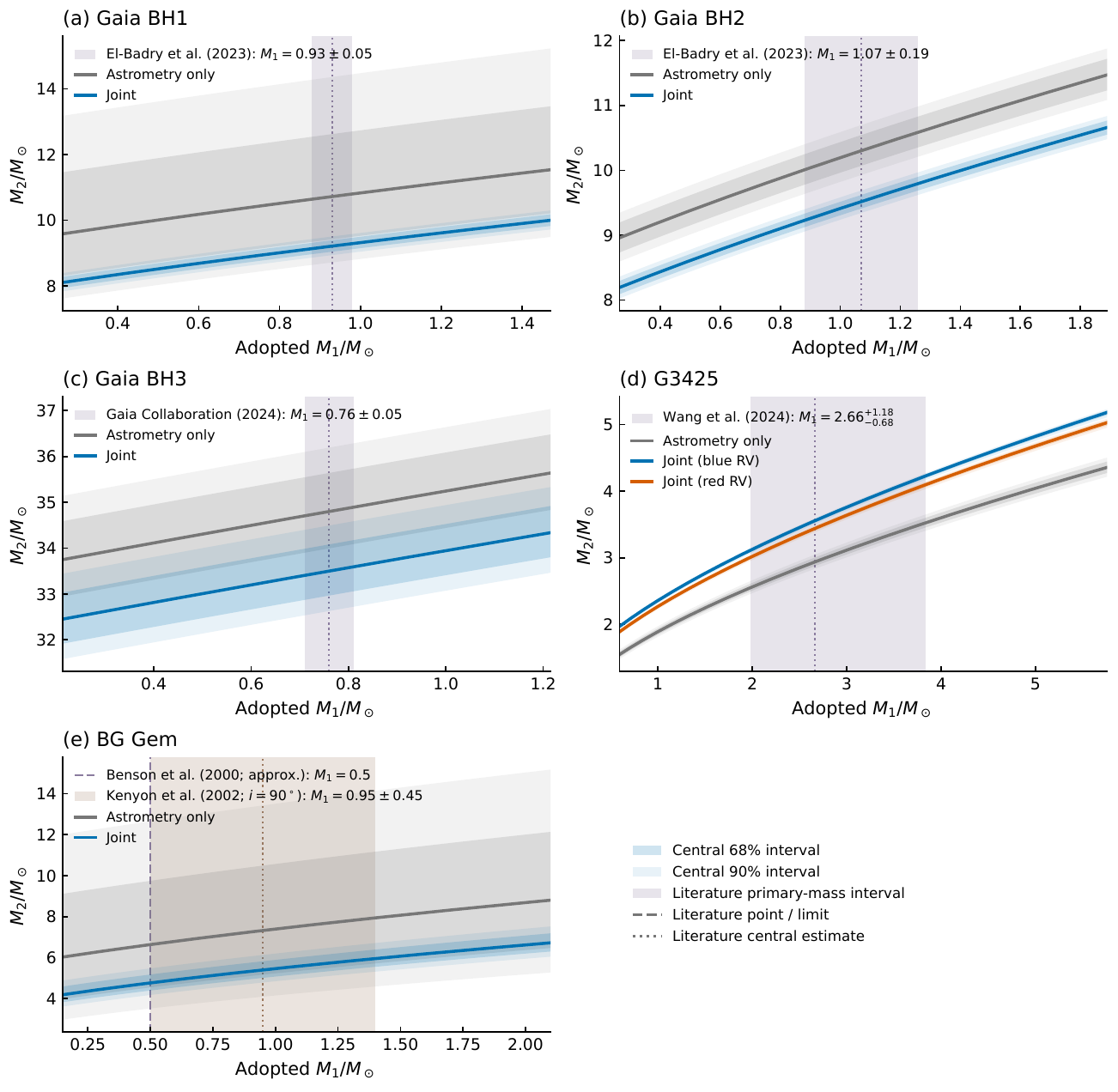}
    \caption{
        Companion mass as a function of the adopted primary mass under the dark-companion assumption.
        Solid curves show posterior medians and shading regions marks the central 68\% and 90\% credible intervals.
        The adopted primary masses come from \citet{2023MNRAS.518.1057E} for \emph{Gaia} BH1, \citet{2023MNRAS.521.4323E} for \emph{Gaia} BH2, \citet{2024A&A...686L...2G} for \emph{Gaia} BH3, \citet{2024NatAs...8.1583W} for G3425, and \citet{2000AJ....119..890B,2002AJ....124.1054K} for BG~Gem. The primary-mass estimate from \citet{2002AJ....124.1054K} assumes an approximately edge-on orbit.
    }
    \label{fig:dark_masses}
\end{figure}

We modeled the three known \emph{Gaia} BH binaries and two BH candidates, G3425 and BG~Gem, assuming negligible companion flux in the \emph{Gaia} $G$ band. Table~\ref{tab:ast_sol} presents the orbital parameters from the $\texttt{ast}_{\rm d}$ and $\texttt{ast+rv}_{\rm d}$ models, together with the astrometric mass functions $f_M$ calculated using Eq.~\eqref{eq:ast_mass_function}. The corresponding companion masses as a function of the adopted primary mass are shown in Fig.~\ref{fig:dark_masses}.

\subsubsection{\emph{Gaia} BH1, BH2, and BH3}

The astrometric and joint fits provide well-constrained orbital solutions for all three known \emph{Gaia} BH binaries. The astrometry-only mass functions are $9.1^{+1.9}_{-1.3}\,M_\odot$, $8.45^{+0.24}_{-0.23}\,M_\odot$, and $33.33^{+0.84}_{-0.80}\,M_\odot$ for \emph{Gaia} BH1, BH2, and BH3, respectively. Adding RVs narrows the credible intervals and gives mass functions of $7.60\pm0.17\,M_\odot$, $7.69\pm0.10\,M_\odot$, and $32.03^{+0.58}_{-0.53}\,M_\odot$. For \emph{Gaia} BH2, the joint fit also yields a larger parallax and a slightly smaller photocentric semi-major axis, resulting in a lower mass function than the astrometry-only fit.

Using primary masses of $0.93\pm0.05\,M_\odot$, $1.07\pm0.19\,M_\odot$, and $0.76\pm0.05\,M_\odot$ from \citet{2024PASP..136a4202N}, \citet{2023MNRAS.521.4323E}, and \citet{2024A&A...686L...2G}, respectively, we derive BH masses of $9.21\pm0.19\,M_\odot$, $9.52^{+0.30}_{-0.31}\,M_\odot$, and $33.50^{+0.59}_{-0.54}\,M_\odot$. Our estimates agree with the published BH masses of $9.27\pm0.10\,M_\odot$, $8.94\pm0.34\,M_\odot$, and $32.70\pm0.82\,M_\odot$, respectively.

\subsubsection{G3425}

The astrometry-only solution of G3425 yields an orbital period of $880.7^{+2.6}_{-2.5}$~d, an inclination of approximately $79.8^\circ$, and a mass function of $f_M=0.808^{+0.035}_{-0.033}\,M_\odot$. In two separate fits we combined the \emph{Gaia} epoch astrometry and RV measurements with either the blue- or red-band RV measurements reported by \citet{2024NatAs...8.1583W}. The joint solutions using the blue- and red-band RV measurements yield similar inclinations of $79.7^\circ$ and $79.9^\circ$, respectively. The corresponding parallaxes are $0.5763^{+0.0057}_{-0.0055}$~mas and $0.5860^{+0.0059}_{-0.0057}$~mas, both smaller than the astrometry-only value of $0.6256\pm0.0080$~mas. The mass functions from the two joint solutions are $1.162^{+0.014}_{-0.017}\,M_\odot$ and $1.093^{+0.016}_{-0.019}\,M_\odot$, respectively.

Adopting the spectroscopic primary-mass estimate of $M_1=2.66^{+1.18}_{-0.68}$ from \citet{2024NatAs...8.1583W}, we obtain companion masses of $3.556^{+0.666}_{-0.448}\,M_\odot$ and $3.441^{+0.651}_{-0.438}\,M_\odot$ for the joint solutions using the blue- and red-band RV measurements, respectively. The companion mass as a function of the adopted primary mass is shown in Fig.~\ref{fig:dark_masses}.

\subsubsection{BG~Gem}

BG~Gem is an interacting eclipsing binary consisting of a K-type star and a more massive companion surrounded by an accretion disk \citep{2000AJ....119..890B,2002AJ....124.1054K}. The astrometry-only solution yields an orbital period of $91.38^{+0.31}_{-0.32}$~d and a mass function of $f_M=5.74^{+3.08}_{-2.05}\,M_\odot$. Combining the 507 \emph{Gaia} AL measurements with 23 \emph{Gaia} RVs and 232 ground-based RVs, we obtain a joint solution with $P=91.639\pm0.011$~d, $e=0.051^{+0.029}_{-0.028}$, and $i=98.2^{+5.3}_{-5.2}$~deg. The joint fit yields a parallax of $\varpi=0.1657^{+0.0094}_{-0.0097}$~mas and a mass function of $f_M=3.90^{+0.40}_{-0.36}\,M_\odot$.

Under the dark-companion assumption, the fifth percentile of the mass-function posterior gives a 95\% lower credible bound of $M_2>3.33\,M_\odot$, independent of the primary mass. Fixing $M_1=0.5\,M_\odot$ following \citet{2000AJ....119..890B}, we obtain a companion mass of $4.77^{+0.41}_{-0.37}\,M_\odot$ from the joint solution. Adopting $M_1=0.95\pm0.45\,M_\odot$ from \citet{2002AJ....124.1054K}, who assumed $\sin i\simeq1$, gives $M_2=5.41^{+0.70}_{-0.70}\,M_\odot$ from the joint solution. The mass constraints are shown in Fig.~\ref{fig:dark_masses}. Since emission from the accretion disk or a luminous companion may contribute to the photocentric motion, we also modeled BG~Gem allowing for non-negligible companion flux (Sect.~\ref{sect:lum_comp}).

\subsection{Orbital solutions under the luminous-companion assumption\label{sect:lum_comp}}

Spectroscopy favors luminous companions for V723~Mon, J0412 \citep{2022MNRAS.512.5620E}, and J0521 \citep{2024ApJ...976..131B}. We also considered a luminous-companion model for BG~Gem to investigate the possible contribution of light associated with the unseen component. For these binaries, the photocentric orbit depends on both the mass ratio $q$ and the \emph{Gaia} $G$-band flux ratio $f_G$. The fitted orbital parameters and component masses are listed in Tables~\ref{tab:ast_sol} and \ref{tab:luminous_mass_constraints}. The mass constraints are shown in Figs.~\ref{fig:dark_luminous_comparison} and \ref{fig:bg_gem_comparison}.

For V723~Mon, both dark- and luminous-companion astrometry-only models yield a photocentric semi-major axis of approximately $0.391$~mas, while the relative orbit remains poorly constrained in the luminous-companion model. The joint luminous-companion solution gives $a_0=0.389^{+0.014}_{-0.015}$~mas and a relative semi-major axis of $a_{\rm rel}=0.932^{+0.032}_{-0.025}$~mas, with a flux ratio of $f_G=0.867^{+0.079}_{-0.073}$. The inferred component masses are $M_1=0.34^{+0.13}_{-0.07}\,M_\odot$ and $M_2=2.60^{+0.20}_{-0.16}\,M_\odot$. The mass-ratio posterior, $q=7.7^{+1.6}_{-1.7}$, remains similar to its uniform prior $\mathcal{U}(5,10)$.

For J0521, both dark- and luminous-companion astrometry-only models give $a_0\simeq0.129$~mas. The joint solution yields $a_0=0.123^{+0.003}_{-0.004}$~mas and $a_{\rm rel}=0.168^{+0.044}_{-0.014}$~mas, with a small flux ratio of $f_G=0.015^{+0.022}_{-0.011}$. The component masses are $M_1=0.5^{+1.2}_{-0.2}\,M_\odot$ and $M_2=1.55^{+0.93}_{-0.25}\,M_\odot$. The mass-ratio posterior again follows its prior, and the component masses are less tightly constrained than in V723~Mon.

For J0412, the astrometry-only luminous-companion model poorly constrains the relative orbit. The joint solution yields $a_{\rm rel}=0.115^{+0.035}_{-0.014}$~mas and $f_G=0.42^{+0.40}_{-0.17}$. Adopting the spectroscopic mass-ratio constraint from \citet{2022MNRAS.512.5620E}, we obtain component masses of $M_1=0.66^{+0.82}_{-0.21}\,M_\odot$ and $M_2=3.3^{+4.2}_{-1.1}\,M_\odot$. The uncertainty in the relative orbit propagates into both masses even with this precise spectroscopic mass ratio.

For BG~Gem, the astrometry-only luminous-companion fit yields a photocentric semi-major axis similar to that of the dark-companion fit, but provides little additional constraint on either $q$ or $f_G$. The joint luminous-companion solution yields $a_0=0.0978^{+0.0071}_{-0.0081}$~mas, $a_1=0.1053^{+0.0061}_{-0.0062}$~mas, and $f_G=0.054^{+0.081}_{-0.040}$. The inferred component masses are $M_1=0.56^{+0.77}_{-0.20}\,M_\odot$ and $M_2=5.1^{+1.1}_{-0.6}\,M_\odot$. The joint fit favors a small companion flux contribution. The mass-ratio posterior closely follows its uniform prior. Given the large uncertainties in the ground-based RV measurements for BG~Gem, we also perform joint fits using only \emph{Gaia} DR4 epoch astrometry and epoch RVs (Sect.~\ref{sect:bg_gem_gaiarv_only}).

\begin{table}[!h]
    \centering
    \caption{Solutions under the luminous-companion assumption.}
    \label{tab:luminous_mass_constraints}
    \footnotesize
    \begingroup
    \fontsize{6}{7}\selectfont
    \setlength{\tabcolsep}{1.4pt}
    \begin{tabular}{ll|cccccccccc}
        \hline\hline
        Alias & Model & $\varpi$ (mas) & $a_1$ (mas) & $a_{\rm rel}$ (mas) & $q$ & $f_G$ & $f_M$ ($M_\odot$) & $M_1$ ($M_\odot$) & $M_2$ ($M_\odot$) & $\text{max}\hat{R}$ & Flag \\
        \hline
        BG~Gem & $\texttt{ast}_{\rm l}$ & $0.161^{+0.011}_{-0.011}$ & $0.148^{+0.031}_{-0.027}$ & $0.169^{+0.041}_{-0.032}$ & $8.3^{+4.5}_{-4.4}$\textsuperscript{\ensuremath{\dagger}} & $0.26^{+0.16}_{-0.17}$\textsuperscript{\ensuremath{\dagger}} & $5.6^{+3.1}_{-2.1}$ & $2.0^{+4.0}_{-1.1}$ & $16^{+15}_{-8}$ & $1.002$ & P \\
BG~Gem & $\texttt{ast+rv}_{\rm l}$ & $0.1669^{+0.0098}_{-0.0097}$ & $0.1053^{+0.0061}_{-0.0062}$ & $0.119^{+0.012}_{-0.009}$ & $8.8^{+4.0}_{-4.3}$\textsuperscript{\ensuremath{\dagger}} & $0.054^{+0.081}_{-0.040}$ & $3.26^{+0.57}_{-0.71}$ & $0.56^{+0.77}_{-0.20}$ & $5.1^{+1.1}_{-0.6}$ & $1.001$ & --- \\
BG~Gem & $\texttt{ast+rv}_{\rm l}^{\rm G}$ & $0.1637^{+0.0096}_{-0.0097}$ & $0.1106^{+0.0067}_{-0.0066}$ & $0.125^{+0.013}_{-0.009}$ & $8.8^{+4.3}_{-4.5}$\textsuperscript{\ensuremath{\dagger}} & $0.062^{+0.092}_{-0.045}$ & $3.89^{+0.82}_{-0.93}$ & $0.7^{+1.0}_{-0.3}$ & $6.3^{+1.6}_{-0.9}$ & $1.001$ & --- \\
V723~Mon & $\texttt{ast}_{\rm l}$ & $2.170^{+0.015}_{-0.015}$ & $1.43^{+0.75}_{-0.57}$ & $1.62^{+0.85}_{-0.65}$ & $7.5^{+1.7}_{-1.7}$\textsuperscript{\ensuremath{\dagger}} & $1.77^{+0.84}_{-0.86}$ & $0.218^{+0.027}_{-0.025}$ & $1.8^{+4.9}_{-1.4}$ & $14^{+35}_{-11}$ & $1.002$ & P \\
V723~Mon & $\texttt{ast+rv}_{\rm l}$ & $2.171^{+0.015}_{-0.014}$ & $0.822^{+0.015}_{-0.013}$ & $0.932^{+0.032}_{-0.025}$ & $7.7^{+1.6}_{-1.7}$\textsuperscript{\ensuremath{\dagger}} & $0.867^{+0.079}_{-0.073}$ & $0.213^{+0.026}_{-0.024}$ & $0.34^{+0.13}_{-0.07}$ & $2.60^{+0.20}_{-0.16}$ & $1.001$ & --- \\
J0521 & $\texttt{ast}_{\rm l}$ & $0.3415^{+0.0080}_{-0.0078}$ & $0.160^{+0.027}_{-0.021}$ & $0.22^{+0.10}_{-0.04}$ & $2.7^{+1.6}_{-1.5}$\textsuperscript{\ensuremath{\dagger}} & $0.15^{+0.10}_{-0.10}$ & $1.06^{+0.18}_{-0.16}$ & $1.4^{+6.3}_{-0.8}$ & $3.9^{+5.1}_{-1.6}$ & $1.002$ & --- \\
J0521 & $\texttt{ast+rv}_{\rm l}$ & $0.3540^{+0.0068}_{-0.0069}$ & $0.1258^{+0.0029}_{-0.0028}$ & $0.168^{+0.044}_{-0.014}$ & $3.0^{+1.4}_{-1.6}$\textsuperscript{\ensuremath{\dagger}} & $0.015^{+0.022}_{-0.011}$ & $0.802^{+0.057}_{-0.065}$ & $0.5^{+1.2}_{-0.2}$ & $1.55^{+0.93}_{-0.25}$ & $1.001$ & --- \\
J0412 & $\texttt{ast}_{\rm l}$ & $0.1962^{+0.0082}_{-0.0088}$ & $0.182^{+0.092}_{-0.071}$ & $0.22^{+0.11}_{-0.09}$ & $5.05^{+0.13}_{-0.12}$ & $1.13^{+0.59}_{-0.62}$ & $0.81^{+0.40}_{-0.29}$ & $5^{+11}_{-4}$ & $23^{+57}_{-18}$ & $1.003$ & P \\
J0412 & $\texttt{ast+rv}_{\rm l}$ & $0.1972^{+0.0080}_{-0.0082}$ & $0.096^{+0.029}_{-0.012}$ & $0.115^{+0.035}_{-0.014}$ & $5.05^{+0.13}_{-0.12}$ & $0.42^{+0.40}_{-0.17}$ & $0.61^{+0.18}_{-0.16}$ & $0.66^{+0.82}_{-0.21}$ & $3.3^{+4.2}_{-1.1}$ & $1.002$ & --- \\
MWC~656 & $\texttt{ast}_{\rm l}$ & $0.463^{+0.010}_{-0.010}$ & $0.05^{+0.10}_{-0.03}$ & $0.30^{+0.66}_{-0.18}$ & $0.191^{+0.039}_{-0.029}$ & $0.109^{+0.061}_{-0.073}$ & $0.0036^{+0.0091}_{-0.0034}$ & $10^{+260}_{-10}$ & $2^{+50}_{-1}$ & $1.019$ & P \\
MWC~656 & $\texttt{ast+rv}_{\rm l}$ & $0.4640^{+0.0100}_{-0.0099}$ & $0.0385^{+0.0082}_{-0.0058}$ & $0.234^{+0.068}_{-0.049}$ & $0.196^{+0.045}_{-0.031}$ & $0.077^{+0.052}_{-0.043}$ & $0.0041^{+0.0055}_{-0.0030}$ & $4.1^{+4.9}_{-2.1}$ & $0.80^{+0.76}_{-0.36}$ & $1.002$ & --- \\
HR~6819 & $\texttt{ast}_{\rm l}$ & $2.547^{+0.064}_{-0.066}$ & $2.65^{+0.94}_{-0.84}$ & $2.82^{+1.00}_{-0.89}$ & $15.7^{+1.1}_{-1.0}$ & $1.54^{+0.66}_{-0.71}$\textsuperscript{\ensuremath{\dagger}} & $4.2^{+2.0}_{-1.4}$ & $6.5^{+9.9}_{-4.4}$ & $100^{+150}_{-70}$ & $1.003$ & P \\
HR~6819 & $\texttt{ast+rv}_{\rm l}$ & $2.58^{+0.10}_{-0.09}$ & $0.83^{+0.31}_{-0.18}$ & $0.88^{+0.33}_{-0.20}$ & $15.7^{+1.2}_{-1.0}$ & $0.65^{+0.46}_{-0.12}$ & $0.45^{+0.31}_{-0.19}$ & $0.19^{+0.28}_{-0.11}$ & $3.0^{+4.5}_{-1.7}$ & $1.531$ & P \\
ALS~8814 & $\texttt{ast}_{\rm l}$ & $0.10^{+0.12}_{-0.07}$ & $6.88^{+0.73}_{-0.88}$ & $8.8^{+0.8}_{-1.2}$ & $4.0^{+0.7}_{-1.1}$ & $0.32^{+0.15}_{-0.09}$ & $(0.03^{+1.28}_{-0.03})\times10^{7}$ & $(0.05^{+1.78}_{-0.04})\times10^{7}$ & $(0.2^{+6.8}_{-0.2})\times10^{7}$ & $1.002$ & P \\
ALS~8814 & $\texttt{ast+rv}_{\rm l}$ & $0.25^{+0.12}_{-0.10}$ & $2.2^{+1.4}_{-0.6}$ & $2.9^{+1.9}_{-0.9}$ & $3.5^{+1.1}_{-1.3}$ & $0.52^{+0.51}_{-0.24}$ & $400^{+1900}_{-300}$ & $2000^{+16000}_{-2000}$ & $6000^{+46000}_{-5000}$ & $1.733$ & P \\

        \hline
    \end{tabular}
    \par
    \endgroup
    \tablecomments{Posterior medians and central 68\% credible intervals. The $\text{max}\hat{R}$ column gives the largest $\hat{R}$ among the monitored parameters for each fit. We considered the chains converged when $\text{max}\hat{R}<1.01$. P indicates a poorly constrained orbital solution. A dagger ($\dagger$) marks a parameter whose posterior remains close to its prior, which means the data provides little information to constrain the corresponding parameter.}
\end{table}

\subsection{Binaries with limited orbital constraints\label{sect:limited_constr}}

For MWC~656, the RV-only fit yields a spectroscopic mass function of $f_{M,\rm RV}=0.0165^{+0.0082}_{-0.0061}\,M_\odot$. Astrometry alone poorly constrains the orbit under both dark- and luminous-companion assumptions. The joint luminous-companion fit gives a relative semi-major axis of $a_{\rm rel}=0.234^{+0.068}_{-0.049}$~mas and a flux ratio of $f_G=0.077^{+0.052}_{-0.043}$. The corresponding component masses are $M_1=4.1^{+4.9}_{-2.1}\,M_\odot$ and $M_2=0.80^{+0.76}_{-0.36}\,M_\odot$. Despite its orbital period of approximately 59~d, MWC~656 has a small photocentric semi-major axis of only $0.0220^{+0.0072}_{-0.0076}$~mas in the joint luminous-companion fit. The joint fit converges, but the small astrometric signal leaves the inclination and relative orbit uncertain. Both component mass posteriors are consequently broad.

For HR~6819, the astrometry-only fit under the dark-companion assumption yields a photocentric orbit with $P=40.631^{+0.036}_{-0.038}$~d, $e=0.51^{+0.09}_{-0.10}$, and $a_0=0.96^{+0.13}_{-0.12}$~mas. These orbital parameters differ from the RV-only solution, which gives $P=40.3391\pm0.0057$~d and $e=0.022^{+0.016}_{-0.014}$. The relative orbit is poorly constrained in the astrometry-only luminous-companion fit, as are the orbits from both joint fits.

ALS~8814 was proposed as a BH host by \citet{2025arXiv250523151A}, and \citet{2025OJAp....8E.128E} subsequently reported signatures of a luminous companion. The RV-only solution yields $P=176.50\pm0.11$~d, $e=0.240\pm0.021$, and $K_1=50.0\pm1.3$~km\,s$^{-1}$, corresponding to a spectroscopic mass function of $f_{M,\rm RV}=2.09^{+0.15}_{-0.14}\,M_\odot$. The RV orbit is well constrained. The astrometry-only and joint orbits are poorly constrained under both companion assumptions.

\subsection{Binaries with poorly constrained orbits\label{sect:poorly_constr}}

BE~Lyn, VFTS~243, and HD~130298 do not yield reliable astrometric orbital solutions. For BE~Lyn the observations cover only part of the proposed orbit, whereas the angular semi-major axes of VFTS~243 and HD~130298 are small.

For BE~Lyn, \citet{2026ApJ..1001L..38N} proposed an orbit with a period of approximately 5811~d and an eccentricity of $e\approx0.999$, based on the light-travel-time effect in the pulsation timings. The proper motions measured by Hipparcos and \emph{Gaia} challenge the proposed massive-companion interpretation \citep{2026PASP..138d4201N}. The orbital period is much longer than the 5.5-year \emph{Gaia} DR4 observing baseline, while the extreme eccentricity makes the orbital motion difficult to constrain over the observed interval. The RV-only, astrometric, and joint fits all give poorly constrained orbits.

VFTS~243 and HD~130298 have short orbital periods of approximately 10.4 and 14.6~d, respectively \citep{2022NatAs...6.1085S,2022A&A...664A.159M}. At the distance of the Large Magellanic Cloud, VFTS~243 has a small angular orbit. HD~130298 is much closer, with a \emph{Gaia} DR3 parallax of $0.39\,{\rm mas}$, but its short orbital period also results in a small angular semi-major axis. In both cases, \emph{Gaia} astrometry does not provide sufficient precision to constrain the orbital motion reliably. For VFTS~243, the RV-only fit yields a spectroscopic mass function of $f_{\rm RV}=0.609^{+0.037}_{-0.036}\,M_\odot$, but the astrometric and joint fits do not reliably constrain the inclination or mass function. For HD~130298, the RV-only fit is also poorly constrained. The available orbits leave the masses of both binaries uncertain.

\section{Discussion\label{sect:discussion}}
\subsection{Effects of neglecting companion light\label{sect:use_dark_on_lum}}

\begin{figure}[!h]
    \centering
    \includegraphics[width=\textwidth]{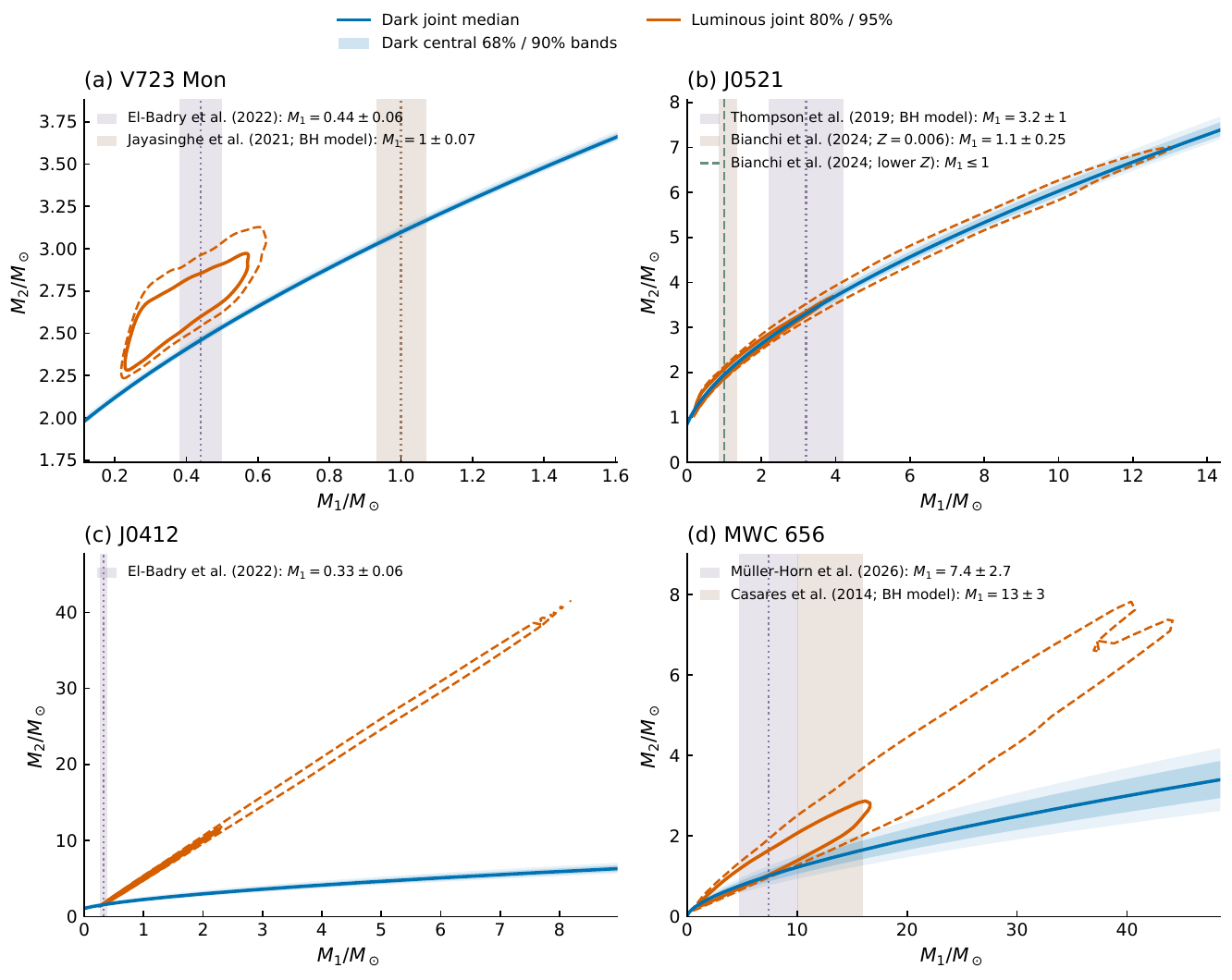}
    \caption{Comparison of the mass constraints from the dark- and luminous-companion joint fits. The blue curves show the posterior median companion mass under the dark-companion assumption as a function of the adopted primary mass, with shaded regions indicating the central 68\% and 90\% credible intervals. The solid and dashed orange contours enclose 80\% and 95\% of the joint component-mass posterior probability under the luminous-companion assumption, respectively. The literature primary-mass constraints are from \citet{2022MNRAS.512.5620E,2021MNRAS.504.2577J} for V723~Mon, \citet{2019Sci...366..637T,2024ApJ...976..131B} for J0521, \citet{2022MNRAS.512.5620E} for J0412, and \citet{2026A&A...708A.187M,2014Natur.505..378C} for MWC~656.}
    \label{fig:dark_luminous_comparison}
\end{figure}

Under the dark-companion assumption, the photocentric semi-major axis $a_0$ equals the primary's barycentric semi-major axis $a_1$. When the companion contributes non-negligible light, the two differ according to Eq.~\eqref{eq:photocenter}, depending on the mass and flux ratios. Since the RV measurements constrain $a_1\sin i$, neglecting the companion flux can affect the fitted inclination, parallax, and orbital semi-major axis. Figure~\ref{fig:dark_luminous_comparison} compares the mass constraints from the two assumptions.

For the dark-companion models, we calculate the conditional companion-mass distribution at each adopted primary mass. For the luminous-companion models, both component masses are derived from the joint posterior samples of the relative orbit and mass ratio.

In V723~Mon, companion light shifts the photocenter away from the primary. The luminous-companion joint fit gives $a_0=0.389^{+0.014}_{-0.015}$~mas and $a_1=0.822^{+0.015}_{-0.013}$~mas, whereas the dark-companion joint fit yields $a_0=a_1=0.7255^{+0.0065}_{-0.0064}$~mas. The fitted parallax also decreases from $2.171^{+0.015}_{-0.014}$~mas in the luminous-companion joint model to $2.000\pm0.017$~mas in the dark-companion joint model, while the astrometric jitter increases from approximately 0.092 to 0.181~mas. The joint fitted mass functions are $1.770^{+0.016}_{-0.013}\,M_\odot$ and $0.213^{+0.026}_{-0.024}\,M_\odot$ under the dark- and luminous-companion assumptions, respectively. The luminous-companion fit yields $M_2=2.60^{+0.20}_{-0.16}\,M_\odot$ in the joint fit.

For J0412, the luminous-companion joint fit gives $a_0\simeq0.061$~mas and $a_1\simeq0.096$~mas. Its mass function is $0.61^{+0.18}_{-0.16}\,M_\odot$, compared with $1.07^{+0.17}_{-0.15}\,M_\odot$ under the dark-companion assumption. Accounting for the secondary's flux allows the primary's barycentric orbit to be larger than the photocentric orbit. Uncertainty in the relative orbit still leads to broad component-mass posteriors, despite the precise spectroscopic mass-ratio prior.

The difference is much smaller for J0521. Its fitted $G$-band flux ratio is $f_G=0.015^{+0.022}_{-0.011}$, so the photocentric orbit closely follows the primary's barycentric motion. The dark- and luminous-companion joint fits yield similar mass functions of approximately $0.854$ and $0.802\,M_\odot$, respectively.

The two assumptions also give different orbits for MWC~656, but the small photocentric semi-major axis leaves too much uncertainty for a meaningful comparison of the masses.

\subsection{Impact of low-precision RV measurements: BG~Gem\label{sect:bg_gem_gaiarv_only}}

The 232 ground-based RV measurements of BG~Gem have relatively large uncertainties. Neither dataset provides uncertainties for individual measurements, so we assigned the reported typical values of 15 and 30~km\,s$^{-1}$, respectively \citep{2000AJ....119..890B,2002AJ....124.1054K}. To examine how these low-precision measurements affect the orbital solution, we repeated the joint fits under both dark- and luminous-companion assumptions using only the 507 \emph{Gaia} AL measurements and 23 \emph{Gaia} RVs.

\begin{figure}[!h]
    \centering
    \includegraphics[width=\textwidth]{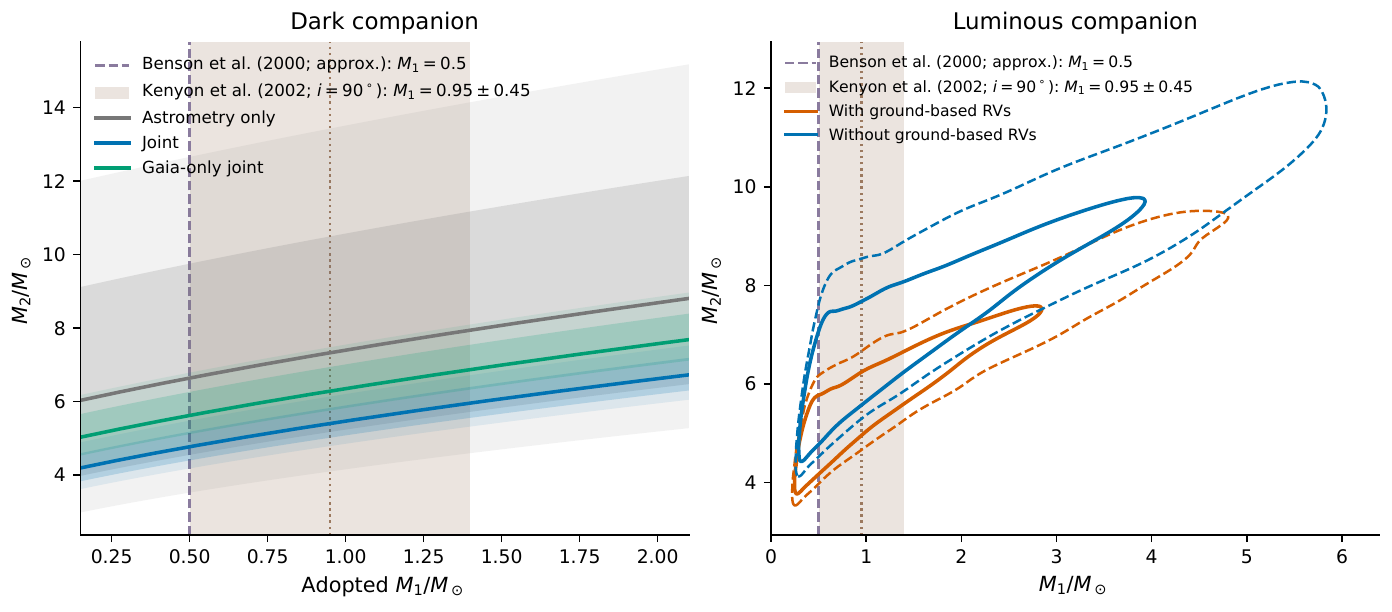}
    \caption{
    Mass constraints for BG~Gem obtained using different selections of RV measurements.
    \textbf{Left:} companion mass as a function of the adopted primary mass under the dark-companion assumption. The three solutions use \emph{Gaia} astrometry alone, \emph{Gaia} astrometry and RVs, and \emph{Gaia} astrometry combined with both \emph{Gaia} and ground-based RVs. Solid curves show posterior medians, and shaded regions mark the central 68\% and 90\% credible intervals. The reference primary masses are from \citet{2000AJ....119..890B,2002AJ....124.1054K}.
    \textbf{Right:} joint component-mass posterior distributions under the luminous-companion assumption, with and without ground-based RV measurements. Solid and dashed contours enclose 80\% and 95\% of the posterior probability, respectively.}
    \label{fig:bg_gem_comparison}
\end{figure}

Under the dark-companion assumption, the \emph{Gaia}-only joint fit gives a mass function of $f_M=4.74^{+0.63}_{-0.50}\,M_\odot$, compared with $3.90^{+0.40}_{-0.36}\,M_\odot$ when the ground-based RVs are included. The corresponding RV semi-amplitudes are $K_1=78.0^{+3.2}_{-2.8}$ and $73.4\pm2.2$~km\,s$^{-1}$, respectively. Including the ground-based measurements also increases the fitted RV jitter from $2.1^{+1.2}_{-1.5}$ to $9.7^{+1.4}_{-1.3}$~km\,s$^{-1}$. The \emph{Gaia}-only solution therefore yields a higher companion mass for a given primary mass (Fig.~\ref{fig:bg_gem_comparison}).

Under the luminous-companion assumption, the median astrometric mass function increases from $3.26^{+0.57}_{-0.71}\,M_\odot$ to $3.89^{+0.82}_{-0.93}\,M_\odot$ when the ground-based RVs are excluded. The corresponding companion mass increases from $5.1^{+1.1}_{-0.6}\,M_\odot$ to $6.3^{+1.6}_{-0.9}\,M_\odot$. The flux-ratio posteriors remain similar, with median values of 0.054 and 0.062, respectively, and the mass ratio closely follows its prior in both fits.

\subsection{Limitations of dynamical mass constraints\label{sect:limitations}}

The component masses inferred under the luminous-companion assumption depend on both the orbital constraints and the adopted mass-ratio and flux-ratio priors. The photocentric semi-major axis depends on $a_{\rm rel}$, $q$, and $f_G$ (see Eq.~\ref{eq:photocenter}), while the RV measurements constrain $a_1\sin i$. Even with both data sets, $q$ and $f_G$ may not be constrained separately without additional information.

\begin{figure}[!h]
    \centering
    \includegraphics[width=0.85\textwidth]{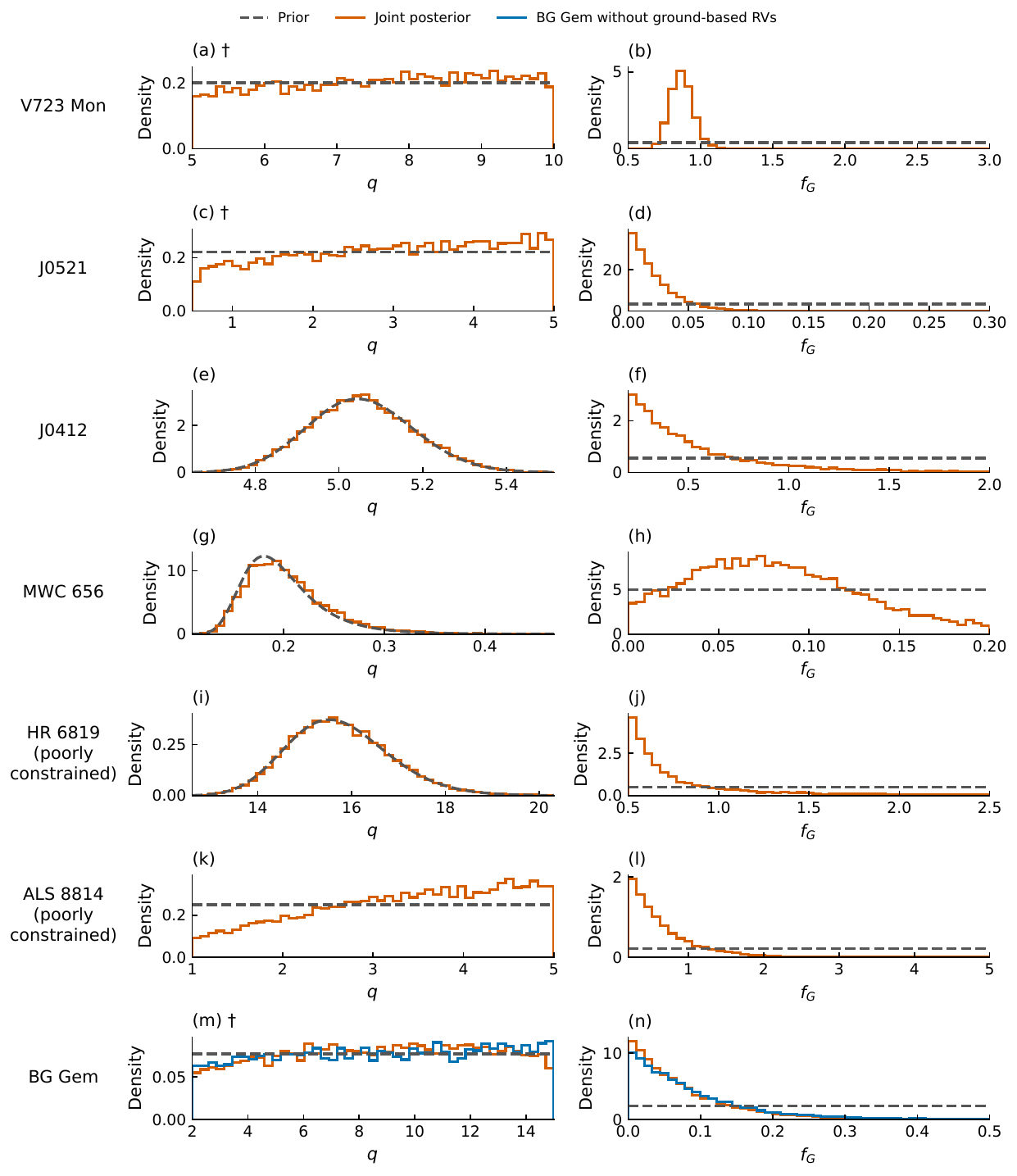}
    \caption{Prior (gray dashed) and joint posterior distributions of the mass ratio $q$ and \emph{Gaia} $G$-band flux ratio $f_G$ under the luminous-companion assumption. The orange distributions are obtained from the joint fits using all available RV measurements. For BG~Gem, the blue distributions show the joint posteriors obtained without ground-based RV measurements. A dagger ($\dagger$) indicates a parameter identified as prior dominated. The joint orbital solutions for HR~6819 and ALS~8814 are poorly constrained.}
    \label{fig:prior_posterior}
\end{figure}

Figure~\ref{fig:prior_posterior} compares the priors and joint posterior distributions of $q$ and $f_G$ for the seven binaries modeled with luminous companions. For V723~Mon, J0521, and BG~Gem, the flux-ratio posteriors are narrower than their adopted uniform priors, whereas the mass-ratio posteriors remain largely prior dominated. The inferred component masses are therefore conditional on the adopted mass-ratio priors.

For J0412 and MWC~656, the mass-ratio posteriors closely follow the adopted spectroscopic priors. The joint fits provide additional information on $f_G$, although the uncertainties remain substantial. The component-mass posteriors consequently remain broad (Fig.~\ref{fig:dark_luminous_comparison}). For HR~6819 and ALS~8814, the joint orbital solutions are poorly constrained, limiting the information that can be obtained on the mass and flux ratios. The narrow mass-ratio posterior for HR~6819 primarily reflects its informative prior.

Under the dark-companion assumption, converting the astrometric mass function into a companion mass requires an estimate of the primary mass. Neglecting companion light can also change the fitted orbital parameters, as seen for V723~Mon in Sect.~\ref{sect:use_dark_on_lum}. For binaries without reliable astrometric orbital constraints, single-lined RVs constrain the spectroscopic mass function. Unmodeled astrometric systematics and RV variations associated with circumstellar mass or complex line profiles may further affect the orbital solutions. More precise astrometry would better determine the orbit, while independent spectroscopy could constrain the mass and flux ratios.
\section{Conclusion\label{sect:concl}}

We fitted orbits for 14 binaries previously reported as confirmed or candidate BH hosts using \emph{Gaia} DR4 epoch astrometry, combined with \emph{Gaia} and ground-based RV measurements where available. The sample includes binaries whose BH interpretations have subsequently been challenged or ruled out. We considered both dark- and luminous-companion assumptions, accounting for the companion's contribution to the photocentric motion in the latter case. We validated our orbital-fitting pipeline using \emph{Gaia} BH1, BH2, and BH3.

Under the dark-companion assumption, the joint fits yield BH masses of $9.21\pm0.19$, $9.52^{+0.30}_{-0.31}$, and $33.50^{+0.59}_{-0.54}\,M_\odot$ for \emph{Gaia} BH1, BH2, and BH3, respectively, consistent with previous measurements. For G3425, adopting a primary mass of $2.66^{+1.18}_{-0.68}\,M_\odot$, the joint fits using the blue- and red-band RV measurements give companion masses of $3.556^{+0.666}_{-0.448}$ and $3.44^{+0.651}_{-0.438}\,M_\odot$, respectively. For BG~Gem, we obtain mass functions of $3.90^{+0.40}_{-0.36}\,M_\odot$ and $4.74^{+0.63}_{-0.50}\,M_\odot$ with and without the ground-based RV measurements, respectively. Under the dark-companion assumption, these correspond to 95\% lower credible bounds on the companion mass of $3.33$ and $3.93\,M_\odot$, respectively.

Allowing for companion light changes the fitted orbits and dynamical masses of V723~Mon and J0412. The dark- and luminous-companion joint fits for J0521 give similar astrometric mass functions. Under the luminous-companion assumption, we obtain companion masses of $2.60^{+0.20}_{-0.16}\,M_\odot$ for V723~Mon, $1.55^{+0.93}_{-0.25}\,M_\odot$ for J0521, and $3.3^{+4.2}_{-1.1}\,M_\odot$ for J0412. For BG~Gem, the luminous-companion fits favor a small companion flux contribution and yield companion masses of $5.1^{+1.1}_{-0.6}\,M_\odot$ and $6.3^{+1.6}_{-0.9}\,M_\odot$ with and without the ground-based RVs, respectively.

For several targets the available observations poorly constrain the dynamical masses. MWC~656 has a small photocentric orbit despite its orbital period of approximately 59~d. The joint orbital solutions for HR~6819 and ALS~8814 remain poorly constrained. BE~Lyn, VFTS~243, and HD~130298 also lack reliable astrometric orbital solutions, owing to their orbital properties and the limited astrometric precision. The precision of the dynamical masses depends on the angular size of the photocentric orbit and the phase coverage of the RV curve. In binaries with two luminous stars, independent spectroscopic constraints on the mass and flux ratios further restrict the allowed component masses.

\begin{acknowledgments}

This work was supported by the National Key R\&D Program of China (Grant No. 2023YFA1607901), National Natural Science Foundation of China (NSFC) through grants 12673081, 12603104 and 12173069, the Talent Plan of Shanghai Branch, Chinese Academy of Sciences with No.CASSHB-QNPD-2023-016, the International Partnership Program of the Chinese Academy of Sciences (Grant No. 018GJHZ2025032FN).

This work has made use of data from the European Space Agency mission \emph{Gaia}\footnote{\url{https://www.cosmos.esa.int/gaia}}, processed by the \textit{Gaia} Data Processing and Analysis Consortium (DPAC)\footnote{\url{https://www.cosmos.esa.int/web/gaia/dpac/consortium}}. Funding for the DPAC has been provided by national institutions, in particular the institutions participating in the \textit{Gaia} Multilateral Agreement.

We thank the developers and contributors of \texttt{ArviZ} \citep{2026zndo..21885631M}, \texttt{astropy} \citep{2022ApJ...935..167A}, \texttt{astroquery} \citep{2019AJ....157...98G}, \texttt{corner} \citep{2016JOSS....1...24F}, \texttt{IPython} \citep{2007CSE.....9c..21P}, \texttt{matplotlib} \citep{2007CSE.....9...90H}, \texttt{numpy} \citep{harris2020array}, \texttt{Octofitter} \citep{2023AJ....166..164T}, \texttt{pandas} \citep{mckinney2010data}, and \texttt{scipy} \citep{2020NatMe..17..261V}.

\end{acknowledgments}

\begin{contribution}

SW developed the software, performed the data analysis, produced the figures, and wrote the original manuscript.
SL contributed to the conceptualization of the study, developed the methodology, guided the analysis, helped interpret the results, and secured the funding.
All authors reviewed and edited the manuscript.

\end{contribution}

\bibliography{ref}

@ARTICLE{2022NatAs...6.1085S,
       author = {{Shenar}, Tomer and {Sana}, Hugues and {Mahy}, Laurent and {El-Badry}, Kareem and {Marchant}, Pablo and {Langer}, Norbert and {Hawcroft}, Calum and {Fabry}, Matthias and {Sen}, Koushik and {Almeida}, Leonardo A. and et al.},
        title = "{An X-ray-quiet black hole born with a negligible kick in a massive binary within the Large Magellanic Cloud}",
      journal = {Nature Astronomy},
         year = 2022,
        month = jul,
       volume = {6},
        pages = {1085-1092},
          doi = {10.1038/s41550-022-01730-y},
archivePrefix = {arXiv},
       eprint = {2207.07675},
 primaryClass = {astro-ph.HE},
       adsurl = {https://ui.adsabs.harvard.edu/abs/2022NatAs...6.1085S}
}

@ARTICLE{2026A&A...714A.288B,
       author = {{Baycroft}, T.~A. and {Faria}, J.~P. and {Delisle}, J.-B.},
        title = "{Bayesian analysis of Gaia epoch astrometry and radial velocities with kima}",
      journal = {\aap},
         year = 2026,
        month = oct,
       volume = {714},
          eid = {A288},
        pages = {A288},
          doi = {10.1051/0004-6361/202661563},
archivePrefix = {arXiv},
       eprint = {2606.24132},
 primaryClass = {astro-ph.EP},
       adsurl = {https://scixplorer.org/abs/2026A&A...714A.288B}
}

@software{2026zndo..21885631M,
       author = {{Martin}, Osvaldo A and {Abril-Pla}, Oriol and {Deklerk}, Jordan and {Axen}, Seth D. and {Carroll}, Colin and {Hartikainen}, Ari and {Vehtari}, Aki},
        title = "{ArviZ: a modular and flexible library for exploratory analysis of Bayesian models}",
         year = 2026,
        month = aug,
          eid = {10.5281/zenodo.21885631},
          doi = {10.5281/zenodo.21885631},
      version = {v1.3.0},
    publisher = {Zenodo},
       adsurl = {https://scixplorer.org/abs/2026zndo..21885631M}
}

@ARTICLE{2007CSE.....9c..21P,
       author = {{Perez}, Fernando and {Granger}, Brian E.},
        title = "{IPython: A System for Interactive Scientific Computing}",
      journal = {Computing in Science and Engineering},
         year = 2007,
        month = jan,
       volume = {9},
       number = {3},
        pages = {21-29},
          doi = {10.1109/MCSE.2007.53},
       adsurl = {https://scixplorer.org/abs/2007CSE.....9c..21P}
}

@ARTICLE{2019AJ....157...98G,
       author = {{Ginsburg}, Adam and {Sip{\H{o}}cz}, Brigitta M. and {Brasseur}, C.~E. and {Cowperthwaite}, Philip S. and {Craig}, Matthew W. and {Deil}, Christoph and {Guillochon}, James and {Guzman}, Giannina and {Liedtke}, Simon and {Lian Lim}, Pey and et al.},
        title = "{astroquery: An Astronomical Web-querying Package in Python}",
      journal = {\aj},
         year = 2019,
        month = mar,
       volume = {157},
       number = {3},
          eid = {98},
        pages = {98},
          doi = {10.3847/1538-3881/aafc33},
archivePrefix = {arXiv},
       eprint = {1901.04520},
 primaryClass = {astro-ph.IM},
       adsurl = {https://scixplorer.org/abs/2019AJ....157...98G}
}

@ARTICLE{2023MNRAS.518.1057E,
       author = {{El-Badry}, Kareem and {Rix}, Hans-Walter and {Quataert}, Eliot and {Howard}, Andrew W. and {Isaacson}, Howard and {Fuller}, Jim and {Hawkins}, Keith and {Breivik}, Katelyn and {Wong}, Kaze W.~K. and {Rodriguez}, Antonio C. and et al.},
        title = "{A Sun-like star orbiting a black hole}",
      journal = {\mnras},
         year = 2023,
        month = jan,
       volume = {518},
       number = {1},
        pages = {1057-1085},
          doi = {10.1093/mnras/stac3140},
archivePrefix = {arXiv},
       eprint = {2209.06833},
 primaryClass = {astro-ph.SR},
       adsurl = {https://ui.adsabs.harvard.edu/abs/2023MNRAS.518.1057E}
}

@ARTICLE{2023MNRAS.521.4323E,
       author = {{El-Badry}, Kareem and {Rix}, Hans-Walter and {Cendes}, Yvette and {Rodriguez}, Antonio C. and {Conroy}, Charlie and {Quataert}, Eliot and {Hawkins}, Keith and {Zari}, Eleonora and {Hobson}, Melissa and {Breivik}, Katelyn and et al.},
        title = "{A red giant orbiting a black hole}",
      journal = {\mnras},
         year = 2023,
        month = may,
       volume = {521},
       number = {3},
        pages = {4323-4348},
          doi = {10.1093/mnras/stad799},
archivePrefix = {arXiv},
       eprint = {2302.07880},
 primaryClass = {astro-ph.SR},
       adsurl = {https://ui.adsabs.harvard.edu/abs/2023MNRAS.521.4323E}
}

@ARTICLE{2024A&A...686L...2G,
       author = {{Gaia Collaboration} and {Panuzzo}, P. and {Mazeh}, T. and {Arenou}, F. and {Holl}, B. and {Caffau}, E. and {Jorissen}, A. and {Babusiaux}, C. and {Gavras}, P. and {Sahlmann}, J. and et al.},
        title = "{Discovery of a dormant 33 solar-mass black hole in pre-release Gaia astrometry}",
      journal = {\aap},
         year = 2024,
        month = jun,
       volume = {686},
          eid = {L2},
        pages = {L2},
          doi = {10.1051/0004-6361/202449763},
archivePrefix = {arXiv},
       eprint = {2404.10486},
 primaryClass = {astro-ph.GA},
       adsurl = {https://ui.adsabs.harvard.edu/abs/2024A&A...686L...2G}
}

@ARTICLE{2019Sci...366..637T,
       author = {{Thompson}, Todd A. and {Kochanek}, Christopher S. and {Stanek}, Krzysztof Z. and {Badenes}, Carles and {Post}, Richard S. and {Jayasinghe}, Tharindu and {Latham}, David W. and {Bieryla}, Allyson and {Esquerdo}, Gilbert A. and {Berlind}, Perry and et al.},
        title = "{A noninteracting low-mass black hole-giant star binary system}",
      journal = {Science},
         year = 2019,
        month = nov,
       volume = {366},
       number = {6465},
        pages = {637-640},
          doi = {10.1126/science.aau4005},
archivePrefix = {arXiv},
       eprint = {1806.02751},
 primaryClass = {astro-ph.HE},
       adsurl = {https://ui.adsabs.harvard.edu/abs/2019Sci...366..637T}
}

@ARTICLE{2020Sci...368.3282V,
       author = {{van den Heuvel}, Ed P.~J. and {Tauris}, Thomas M.},
        title = "{Comment on {\textquotedblleft}A noninteracting low-mass black hole-giant star binary system{\textquotedblright}}",
      journal = {Science},
         year = 2020,
        month = may,
       volume = {368},
       number = {6491},
          eid = {eaba3282},
        pages = {eaba3282},
          doi = {10.1126/science.aba3282},
archivePrefix = {arXiv},
       eprint = {2005.04896},
 primaryClass = {astro-ph.SR},
       adsurl = {https://ui.adsabs.harvard.edu/abs/2020Sci...368.3282V}
}

@ARTICLE{2024ApJ...976..131B,
       author = {{Bianchi}, Luciana and {Hutchings}, John and {Bohlin}, Ralph and {Thilker}, David and {Berti}, Emanuele},
        title = "{Revealing the Elusive Companion of the Red Giant Binary 2MASS J05215658+4359220 from UV HST and Astrosat/UVIT Data}",
      journal = {\apj},
         year = 2024,
        month = nov,
       volume = {976},
       number = {1},
          eid = {131},
        pages = {131},
          doi = {10.3847/1538-4357/ad712f},
archivePrefix = {arXiv},
       eprint = {2409.06906},
 primaryClass = {astro-ph.SR},
       adsurl = {https://ui.adsabs.harvard.edu/abs/2024ApJ...976..131B}
}

@ARTICLE{2021MNRAS.504.2577J,
       author = {{Jayasinghe}, T. and {Stanek}, K.~Z. and {Thompson}, Todd A. and {Kochanek}, C.~S. and {Rowan}, D.~M. and {Vallely}, P.~J. and {Strassmeier}, K.~G. and {Weber}, M. and {Hinkle}, J.~T. and {Hambsch}, F.-J. and et al.},
        title = "{A unicorn in monoceros: the 3 M$_{☉}$ dark companion to the bright, nearby red giant V723 Mon is a non-interacting, mass-gap black hole candidate}",
      journal = {\mnras},
         year = 2021,
        month = jun,
       volume = {504},
       number = {2},
        pages = {2577-2602},
          doi = {10.1093/mnras/stab907},
archivePrefix = {arXiv},
       eprint = {2101.02212},
 primaryClass = {astro-ph.SR},
       adsurl = {https://ui.adsabs.harvard.edu/abs/2021MNRAS.504.2577J}
}

@ARTICLE{2026A&A...715A..50W,
       author = {{Wen}, Shangyu and {Liao}, Shilong and {Qi}, Zhaoxiang and {Fu}, Zhensen and {Peng}, Xiyan and {Ding}, Ye and {Wu}, Qiqi and {Xu}, Qi and {Sun}, Xun and {Zhu}, Keyu and {Yu}, Yong},
        title = "{A pilot study on the astrometric capability of CSST: Detecting astrometric binaries with Gaia synergy via simulated data}",
      journal = {\aap},
         year = 2026,
        month = nov,
       volume = {715},
          eid = {A50},
        pages = {A50},
          doi = {10.1051/0004-6361/202558478},
       adsurl = {https://ui.adsabs.harvard.edu/abs/2026A&A...715A..50W}
}

@ARTICLE{2025A&A...693A.124G,
       author = {{Gosset}, E. and {Damerdji}, Y. and {Morel}, T. and {Delchambre}, L. and {Halbwachs}, J.-L. and {Sadowski}, G. and {Pourbaix}, D. and {Sozzetti}, A. and {Panuzzo}, P. and {Arenou}, F.},
        title = "{Gaia Data Release 3: Spectroscopic binary-star orbital solutions: The SB1 processing chain}",
      journal = {\aap},
         year = 2025,
        month = jan,
       volume = {693},
          eid = {A124},
        pages = {A124},
          doi = {10.1051/0004-6361/202450600},
archivePrefix = {arXiv},
       eprint = {2410.14372},
 primaryClass = {astro-ph.SR},
       adsurl = {https://ui.adsabs.harvard.edu/abs/2025A&A...693A.124G}
}

@ARTICLE{2022MNRAS.512.5620E,
       author = {{El-Badry}, Kareem and {Seeburger}, Rhys and {Jayasinghe}, Tharindu and {Rix}, Hans-Walter and {Almada}, Silvia and {Conroy}, Charlie and {Price-Whelan}, Adrian M. and {Burdge}, Kevin},
        title = "{Unicorns and giraffes in the binary zoo: stripped giants with subgiant companions}",
      journal = {\mnras},
         year = 2022,
        month = jun,
       volume = {512},
       number = {4},
        pages = {5620-5641},
          doi = {10.1093/mnras/stac815},
archivePrefix = {arXiv},
       eprint = {2203.06348},
 primaryClass = {astro-ph.SR},
       adsurl = {https://ui.adsabs.harvard.edu/abs/2022MNRAS.512.5620E}
}

@ARTICLE{2009ApJS..182..205W,
       author = {{Wright}, J.~T. and {Howard}, A.~W.},
        title = "{Efficient Fitting of Multiplanet Keplerian Models to Radial Velocity and Astrometry Data}",
      journal = {\apjs},
         year = 2009,
        month = may,
       volume = {182},
       number = {1},
        pages = {205-215},
          doi = {10.1088/0067-0049/182/1/205},
archivePrefix = {arXiv},
       eprint = {0904.3725},
 primaryClass = {astro-ph.SR},
       adsurl = {https://ui.adsabs.harvard.edu/abs/2009ApJS..182..205W}
}

@ARTICLE{2020A&A...637L...3R,
       author = {{Rivinius}, Th. and {Baade}, D. and {Hadrava}, P. and {Heida}, M. and {Klement}, R.},
        title = "{A naked-eye triple system with a nonaccreting black hole in the inner binary}",
      journal = {\aap},
         year = 2020,
        month = may,
       volume = {637},
          eid = {L3},
        pages = {L3},
          doi = {10.1051/0004-6361/202038020},
archivePrefix = {arXiv},
       eprint = {2005.02541},
 primaryClass = {astro-ph.SR},
       adsurl = {https://ui.adsabs.harvard.edu/abs/2020A&A...637L...3R}
}

@ARTICLE{2022A&A...659L...3F,
       author = {{Frost}, A.~J. and {Bodensteiner}, J. and {Rivinius}, Th. and {Baade}, D. and {Merand}, A. and {Selman}, F. and {Abdul-Masih}, M. and {Banyard}, G. and {Bordier}, E. and {Dsilva}, K. and et al.},
        title = "{HR 6819 is a binary system with no black hole. Revisiting the source with infrared interferometry and optical integral field spectroscopy}",
      journal = {\aap},
         year = 2022,
        month = mar,
       volume = {659},
          eid = {L3},
        pages = {L3},
          doi = {10.1051/0004-6361/202143004},
archivePrefix = {arXiv},
       eprint = {2203.01359},
 primaryClass = {astro-ph.SR},
       adsurl = {https://ui.adsabs.harvard.edu/abs/2022A&A...659L...3F}
}

@ARTICLE{2025A&A...694A.208K,
       author = {{Klement}, R. and {Rivinius}, Th. and {Baade}, D. and {M{\'e}rand}, A. and {Bodensteiner}, J. and {Frost}, A.~J. and {Sana}, H. and {Shenar}, T. and {Gies}, D.~R. and {Hadrava}, P.},
        title = "{VLTI/GRAVITY enables the determination of the first dynamical masses of a classical Be + stripped and bloated pre-subdwarf binary}",
      journal = {\aap},
         year = 2025,
        month = feb,
       volume = {694},
          eid = {A208},
        pages = {A208},
          doi = {10.1051/0004-6361/202453248},
archivePrefix = {arXiv},
       eprint = {2501.04103},
 primaryClass = {astro-ph.SR},
       adsurl = {https://ui.adsabs.harvard.edu/abs/2025A&A...694A.208K}
}

@ARTICLE{2026A&A...705A.225P,
       author = {{Picco}, A. and {Marchant}, P. and {Sana}, H. and {Bodensteiner}, J. and {Shenar}, T. and {Frost}, A.~J. and {Deshmukh}, K. and {Mombarg}, J.~S.~G. and {Pauli}, D. and {Willcox}, R. and et al.},
        title = "{HR6819: a puffed-up stripped star system challenging stable mass transfer theory}",
      journal = {\aap},
         year = 2026,
        month = jan,
       volume = {705},
          eid = {A225},
        pages = {A225},
          doi = {10.1051/0004-6361/202556556},
archivePrefix = {arXiv},
       eprint = {2509.21521},
 primaryClass = {astro-ph.SR},
       adsurl = {https://ui.adsabs.harvard.edu/abs/2026A&A...705A.225P}
}

@ARTICLE{2014Natur.505..378C,
       author = {{Casares}, J. and {Negueruela}, I. and {Rib{\'o}}, M. and {Ribas}, I. and {Paredes}, J.~M. and {Herrero}, A. and {Sim{\'o}n-D{\'\i}az}, S.},
        title = "{A Be-type star with a black-hole companion}",
      journal = {\nat},
         year = 2014,
        month = jan,
       volume = {505},
       number = {7483},
        pages = {378-381},
          doi = {10.1038/nature12916},
archivePrefix = {arXiv},
       eprint = {1401.3711},
 primaryClass = {astro-ph.SR},
       adsurl = {https://ui.adsabs.harvard.edu/abs/2014Natur.505..378C}
}

@ARTICLE{2025arXiv250523151A,
       author = {{An}, Qian-Yu and {Huang}, Yang and {Gu}, Wei-Min and {Shao}, Yong and {Zhang}, Zhi-Xiang and {Yi}, Tuan and {Lailey}, B.~D. and {Sigut}, T.~A.~A. and {Akira Rocha}, Kyle and {Sun}, Meng and et al.},
        title = "{A Be star-black hole binary with a wide orbit from LAMOST time-domain survey}",
      journal = {arXiv e-prints},
         year = 2025,
        month = may,
          eid = {arXiv:2505.23151},
        pages = {arXiv:2505.23151},
          doi = {10.48550/arXiv.2505.23151},
archivePrefix = {arXiv},
       eprint = {2505.23151},
 primaryClass = {astro-ph.SR},
       adsurl = {https://ui.adsabs.harvard.edu/abs/2025arXiv250523151A}
}

@ARTICLE{2025OJAp....8E.128E,
       author = {{El-Badry}, Kareem and {Fabry}, Matthias and {Sana}, Hugues and {Shenar}, Tomer and {Seeburger}, Rhys},
        title = "{Complex spectral variability and hints of a luminous companion in the Be star + black hole binary candidate ALS 8814}",
      journal = {The Open Journal of Astrophysics},
         year = 2025,
        month = sep,
       volume = {8},
          eid = {128},
        pages = {128},
          doi = {10.33232/001c.143907},
archivePrefix = {arXiv},
       eprint = {2509.01545},
 primaryClass = {astro-ph.SR},
       adsurl = {https://ui.adsabs.harvard.edu/abs/2025OJAp....8E.128E}
}

@ARTICLE{2024NatAs...8.1583W,
       author = {{Wang}, Song and {Zhao}, Xinlin and {Feng}, Fabo and {Ge}, Hongwei and {Shao}, Yong and {Cui}, Yingzhen and {Gao}, Shijie and {Zhang}, Lifu and {Wang}, Pei and {Li}, Xue and et al.},
        title = "{A potential mass-gap black hole in a wide binary with a circular orbit}",
      journal = {Nature Astronomy},
         year = 2024,
        month = dec,
       volume = {8},
        pages = {1583-1591},
          doi = {10.1038/s41550-024-02359-9},
archivePrefix = {arXiv},
       eprint = {2409.06352},
 primaryClass = {astro-ph.SR},
       adsurl = {https://ui.adsabs.harvard.edu/abs/2024NatAs...8.1583W}
}

@ARTICLE{2026A&A...710A.398L,
       author = {{Liao}, Shilong and {Ding}, Ye and {Wen}, Shangyu and {Qi}, Zhaoxiang and {Wu}, Qiqi},
        title = "{Constraining the inclination of binary system orbits with the astrometric excess noise from Gaia DR3}",
      journal = {\aap},
         year = 2026,
        month = jul,
       volume = {710},
          eid = {A398},
        pages = {A398},
          doi = {10.1051/0004-6361/202452921},
archivePrefix = {arXiv},
       eprint = {2605.25482},
 primaryClass = {astro-ph.IM},
       adsurl = {https://ui.adsabs.harvard.edu/abs/2026A&A...710A.398L}
}

@ARTICLE{2026ApJ..1001L..38N,
       author = {{Niu}, Jia-Shu and {Zhang}, Ying and {Xue}, Hui-Fang},
        title = "{BE Lyncis: A Pulsating Star in the Most Eccentric Binary with a Massive Unseen Companion}",
      journal = {\apjl},
         year = 2026,
        month = apr,
       volume = {1001},
       number = {2},
          eid = {L38},
        pages = {L38},
          doi = {10.3847/2041-8213/ae5be3},
archivePrefix = {arXiv},
       eprint = {2601.12999},
 primaryClass = {astro-ph.SR},
       adsurl = {https://ui.adsabs.harvard.edu/abs/2026ApJ..1001L..38N}
}

@ARTICLE{2026PASP..138d4201N,
       author = {{Nagarajan}, Pranav and {El-Badry}, Kareem and {Maccarone}, Thomas J. and {Iorio}, Giuliano and {Rastello}, Sara and {M{\"u}ller-Horn}, Johanna},
        title = "{BE Lyncis is not a Black Hole Binary: Lessons from Gaia and Hipparcos Astrometry}",
      journal = {\pasp},
         year = 2026,
        month = apr,
       volume = {138},
       number = {4},
          eid = {044201},
        pages = {044201},
          doi = {10.1088/1538-3873/ae52b6},
archivePrefix = {arXiv},
       eprint = {2601.22071},
 primaryClass = {astro-ph.SR},
       adsurl = {https://ui.adsabs.harvard.edu/abs/2026PASP..138d4201N}
}

@ARTICLE{2026OJAp....972274E,
       author = {{El-Badry}, Kareem and {Latham}, David W. and {Rix}, Hans-Walter and {Bieryla}, Allyson and {Buchhave}, Lars A. and {Shahaf}, Sahar and {Mazeh}, Tsevi and {M{\"u}ller-Horn}, Johanna and {Nagarajan}, Pranav and {Yamaguchi}, Natsuko and et al.},
        title = "{Spectroscopic follow-up of compact object binary candidates from Gaia DR3: White dwarfs, neutron stars, black holes, and the parallax zeropoint}",
      journal = {The Open Journal of Astrophysics},
         year = 2026,
        month = oct,
       volume = {9},
        pages = {72274},
          doi = {10.33232/001c.172274},
archivePrefix = {arXiv},
       eprint = {2608.06453},
 primaryClass = {astro-ph.SR},
       adsurl = {https://ui.adsabs.harvard.edu/abs/2026OJAp....972274E}
}

@ARTICLE{2024PASP..136a4202N,
       author = {{Nagarajan}, Pranav and {El-Badry}, Kareem and {Triaud}, Amaury H.~M.~J. and {Baycroft}, Thomas A. and {Latham}, David and {Bieryla}, Allyson and {Buchhave}, Lars A. and {Rix}, Hans-Walter and {Quataert}, Eliot and {Howard}, Andrew and et al.},
        title = "{ESPRESSO Observations of Gaia BH1: High-precision Orbital Constraints and no Evidence for an Inner Binary}",
      journal = {\pasp},
         year = 2024,
        month = jan,
       volume = {136},
       number = {1},
          eid = {014202},
        pages = {014202},
          doi = {10.1088/1538-3873/ad1ba7},
archivePrefix = {arXiv},
       eprint = {2312.05313},
 primaryClass = {astro-ph.SR},
       adsurl = {https://ui.adsabs.harvard.edu/abs/2024PASP..136a4202N}
}

@ARTICLE{2002AJ....124.1054K,
       author = {{Kenyon}, Scott J. and {Groot}, Paul J. and {Benson}, Priscilla},
        title = "{The Eclipsing Binary BG Geminorum: Improved Constraints on the Orbit and the Structure of the Accretion Disk}",
      journal = {\aj},
         year = 2002,
        month = aug,
       volume = {124},
       number = {2},
        pages = {1054-1059},
          doi = {10.1086/341651},
archivePrefix = {arXiv},
       eprint = {astro-ph/0205157},
 primaryClass = {astro-ph},
       adsurl = {https://ui.adsabs.harvard.edu/abs/2002AJ....124.1054K}
}

@ARTICLE{2022MNRAS.516.5945J,
       author = {{Jayasinghe}, T. and {Thompson}, Todd A. and {Kochanek}, C.~S. and {Stanek}, K.~Z. and {Rowan}, D.~M. and {Martin}, D.~V. and {El-Badry}, Kareem and {Vallely}, P.~J. and {Hinkle}, J.~T. and {Huber}, D. and et al.},
        title = "{The 'Giraffe': discovery of a stripped red giant in an interacting binary with an 2 M$_{☉}$ lower giant}",
      journal = {\mnras},
         year = 2022,
        month = nov,
       volume = {516},
       number = {4},
        pages = {5945-5963},
          doi = {10.1093/mnras/stac2187},
archivePrefix = {arXiv},
       eprint = {2201.11131},
 primaryClass = {astro-ph.SR},
       adsurl = {https://ui.adsabs.harvard.edu/abs/2022MNRAS.516.5945J}
}

@ARTICLE{2000AJ....119..890B,
       author = {{Benson}, Priscilla and {Dullighan}, Allyn and {Bonanos}, Alceste and {McLeod}, K.~K. and {Kenyon}, Scott J.},
        title = "{An Optical Study of BG Geminorum: An Ellipsoidal Binary with an Unseen Primary Star}",
      journal = {\aj},
         year = 2000,
        month = feb,
       volume = {119},
       number = {2},
        pages = {890-900},
          doi = {10.1086/301230},
archivePrefix = {arXiv},
       eprint = {astro-ph/9911179},
 primaryClass = {astro-ph},
       adsurl = {https://ui.adsabs.harvard.edu/abs/2000AJ....119..890B}
}

@ARTICLE{2022ApJS..259...35A,
       author = {{Abdurro'uf} and {Accetta}, Katherine and {Aerts}, Conny and {Silva Aguirre}, V{\'\i}ctor and {Ahumada}, Romina and {Ajgaonkar}, Nikhil and {Filiz Ak}, N. and {Alam}, Shadab and {Allende Prieto}, Carlos and {Almeida}, Andr{\'e}s and et al.},
        title = "{The Seventeenth Data Release of the Sloan Digital Sky Surveys: Complete Release of MaNGA, MaStar, and APOGEE-2 Data}",
      journal = {\apjs},
         year = 2022,
        month = apr,
       volume = {259},
       number = {2},
          eid = {35},
        pages = {35},
          doi = {10.3847/1538-4365/ac4414},
archivePrefix = {arXiv},
       eprint = {2112.02026},
 primaryClass = {astro-ph.GA},
       adsurl = {https://ui.adsabs.harvard.edu/abs/2022ApJS..259...35A}
}

@ARTICLE{2023AJ....166....6C,
       author = {{Chakrabarti}, Sukanya and {Simon}, Joshua D. and {Craig}, Peter A. and {Reggiani}, Henrique and {Brandt}, Timothy D. and {Guhathakurta}, Puragra and {Dalba}, Paul A. and {Kirby}, Evan N. and {Chang}, Philip and {Hey}, Daniel R. and et al.},
        title = "{A Noninteracting Galactic Black Hole Candidate in a Binary System with a Main-sequence Star}",
      journal = {\aj},
         year = 2023,
        month = jul,
       volume = {166},
       number = {1},
          eid = {6},
        pages = {6},
          doi = {10.3847/1538-3881/accf21},
archivePrefix = {arXiv},
       eprint = {2210.05003},
 primaryClass = {astro-ph.GA},
       adsurl = {https://ui.adsabs.harvard.edu/abs/2023AJ....166....6C}
}

@ARTICLE{2022ApJ...935..167A,
       author = {{Astropy Collaboration} and {Price-Whelan}, Adrian M. and {Lim}, Pey Lian and {Earl}, Nicholas and {Starkman}, Nathaniel and {Bradley}, Larry and {Shupe}, David L. and {Patil}, Aarya A. and {Corrales}, Lia and {Brasseur}, C.~E. and {N{\"o}the}, Maximilian and {Donath}, Axel and {Tollerud}, Erik and {Morris}, Brett M. and {Ginsburg}, Adam and {Vaher}, Eero and {Weaver}, Benjamin A. and {Tocknell}, James and {Jamieson}, William and {van Kerkwijk}, Marten H. and {Robitaille}, Thomas P. and {Merry}, Bruce and {Bachetti}, Matteo and {G{\"u}nther}, H. Moritz and {Aldcroft}, Thomas L. and {Alvarado-Montes}, Jaime A. and {Archibald}, Anne M. and {B{\'o}di}, Attila and {Bapat}, Shreyas and {Barentsen}, Geert and {Baz{\'a}n}, Juanjo and {Biswas}, Manish and {Boquien}, M{\'e}d{\'e}ric and {Burke}, D.~J. and {Cara}, Daria and {Cara}, Mihai and {Conroy}, Kyle E. and {Conseil}, Simon and {Craig}, Matthew W. and {Cross}, Robert M. and {Cruz}, Kelle L. and {D'Eugenio}, Francesco and {Dencheva}, Nadia and {Devillepoix}, Hadrien A.~R. and {Dietrich}, J{\"o}rg P. and {Eigenbrot}, Arthur Davis and {Erben}, Thomas and {Ferreira}, Leonardo and {Foreman-Mackey}, Daniel and {Fox}, Ryan and {Freij}, Nabil and {Garg}, Suyog and {Geda}, Robel and {Glattly}, Lauren and {Gondhalekar}, Yash and {Gordon}, Karl D. and {Grant}, David and {Greenfield}, Perry and {Groener}, Austen M. and {Guest}, Steve and {Gurovich}, Sebastian and {Handberg}, Rasmus and {Hart}, Akeem and {Hatfield-Dodds}, Zac and {Homeier}, Derek and {Hosseinzadeh}, Griffin and {Jenness}, Tim and {Jones}, Craig K. and {Joseph}, Prajwel and {Kalmbach}, J. Bryce and {Karamehmetoglu}, Emir and {Ka{\l}uszy{\'n}ski}, Miko{\l}aj and {Kelley}, Michael S.~P. and {Kern}, Nicholas and {Kerzendorf}, Wolfgang E. and {Koch}, Eric W. and {Kulumani}, Shankar and {Lee}, Antony and {Ly}, Chun and {Ma}, Zhiyuan and {MacBride}, Conor and {Maljaars}, Jakob M. and {Muna}, Demitri and {Murphy}, N.~A. and {Norman}, Henrik and {O'Steen}, Richard and {Oman}, Kyle A. and {Pacifici}, Camilla and {Pascual}, Sergio and {Pascual-Granado}, J. and {Patil}, Rohit R. and {Perren}, Gabriel I. and {Pickering}, Timothy E. and {Rastogi}, Tanuj and {Roulston}, Benjamin R. and {Ryan}, Daniel F. and {Rykoff}, Eli S. and {Sabater}, Jose and {Sakurikar}, Parikshit and {Salgado}, Jes{\'u}s and {Sanghi}, Aniket and {Saunders}, Nicholas and {Savchenko}, Volodymyr and {Schwardt}, Ludwig and {Seifert-Eckert}, Michael and {Shih}, Albert Y. and {Jain}, Anany Shrey and {Shukla}, Gyanendra and {Sick}, Jonathan and {Simpson}, Chris and {Singanamalla}, Sudheesh and {Singer}, Leo P. and {Singhal}, Jaladh and {Sinha}, Manodeep and {Sip{\H{o}}cz}, Brigitta M. and {Spitler}, Lee R. and {Stansby}, David and {Streicher}, Ole and {{\v{S}}umak}, Jani and {Swinbank}, John D. and {Taranu}, Dan S. and {Tewary}, Nikita and {Tremblay}, Grant R. and {de Val-Borro}, Miguel and {Van Kooten}, Samuel J. and {Vasovi{\'c}}, Zlatan and {Verma}, Shresth and {de Miranda Cardoso}, Jos{\'e} Vin{\'\i}cius and {Williams}, Peter K.~G. and {Wilson}, Tom J. and {Winkel}, Benjamin and {Wood-Vasey}, W.~M. and {Xue}, Rui and {Yoachim}, Peter and {Zhang}, Chen and {Zonca}, Andrea and {Astropy Project Contributors}},
        title = "{The Astropy Project: Sustaining and Growing a Community-oriented Open-source Project and the Latest Major Release (v5.0) of the Core Package}",
      journal = {\apj},
         year = 2022,
        month = aug,
       volume = {935},
       number = {2},
          eid = {167},
        pages = {167},
          doi = {10.3847/1538-4357/ac7c74},
archivePrefix = {arXiv},
       eprint = {2206.14220},
 primaryClass = {astro-ph.IM},
       adsurl = {https://ui.adsabs.harvard.edu/abs/2022ApJ...935..167A}
}

@ARTICLE{2016JOSS....1...24F,
       author = {{Foreman-Mackey}, Daniel},
        title = "{corner.py: Scatterplot matrices in Python}",
      journal = {The Journal of Open Source Software},
         year = 2016,
        month = jun,
       volume = {1},
        pages = {24},
          doi = {10.21105/joss.00024},
       adsurl = {https://ui.adsabs.harvard.edu/abs/2016JOSS....1...24F}
}

@ARTICLE{2007CSE.....9...90H,
       author = {{Hunter}, John D.},
        title = "{Matplotlib: A 2D Graphics Environment}",
      journal = {Computing in Science and Engineering},
         year = 2007,
        month = may,
       volume = {9},
       number = {3},
        pages = {90-95},
          doi = {10.1109/MCSE.2007.55},
       adsurl = {https://ui.adsabs.harvard.edu/abs/2007CSE.....9...90H}
}

@ARTICLE{harris2020array,
 title         = {Array programming with {NumPy}},
 author        = {Charles R. Harris and K. Jarrod Millman and St{\'{e}}fan J.
                 van der Walt and Ralf Gommers and Pauli Virtanen and David
                 Cournapeau and Eric Wieser and Julian Taylor and Sebastian
                 Berg and Nathaniel J. Smith and Robert Kern and Matti Picus
                 and Stephan Hoyer and Marten H. van Kerkwijk and Matthew
                 Brett and Allan Haldane and Jaime Fern{\'{a}}ndez del
                 R{\'{i}}o and Mark Wiebe and Pearu Peterson and Pierre
                 G{\'{e}}rard-Marchant and Kevin Sheppard and Tyler Reddy and
                 Warren Weckesser and Hameer Abbasi and Christoph Gohlke and
                 Travis E. Oliphant},
 year          = {2020},
 month         = sep,
 journal       = {Nature},
 volume        = {585},
 number        = {7825},
 pages         = {357--362},
 doi           = {10.1038/s41586-020-2649-2},
 publisher     = {Springer Science and Business Media {LLC}},
 url           = {https://doi.org/10.1038/s41586-020-2649-2}
}

@ARTICLE{2023AJ....166..164T,
       author = {{Thompson}, William and {Lawrence}, Jensen and {Blakely}, Dori and {Marois}, Christian and {Wang}, Jason and {Giordano}, Mos{\'e} and {Brandt}, Timothy and {Johnstone}, Doug and {Ruffio}, Jean-Baptiste and {Ammons}, S. Mark and {Crotts}, Katie A. and {Do {\'O}}, Clarissa R. and {Gonzales}, Eileen C. and {Rice}, Malena},
        title = "{Octofitter: Fast, Flexible, and Accurate Orbit Modeling to Detect Exoplanets}",
      journal = {\aj},
         year = 2023,
        month = oct,
       volume = {166},
       number = {4},
          eid = {164},
        pages = {164},
          doi = {10.3847/1538-3881/acf5cc},
archivePrefix = {arXiv},
       eprint = {2402.01971},
 primaryClass = {astro-ph.EP},
       adsurl = {https://ui.adsabs.harvard.edu/abs/2023AJ....166..164T}
}

@inproceedings{mckinney2010data,
  author = {McKinney, Wes},
  title = {Data Structures for Statistical Computing in Python},
  pages = {56--61},
  bookpagination = {page},
  publisher = {SciPy},
  series = {Proceedings of the Python in Science Conference},
  editor = {{van der Walt}, St{\'e}fan and Millman, Jarrod},
  booktitle = {Proceedings of the 9th Python in Science Conference},
  year = {2010},
  doi = {10.25080/Majora-92bf1922-00a},
  booksubtitle = {SciPy 2010},
  eventtitle = {Python in Science Conference},
  venue = {Austin, Texas},
  eventdate = {June 28 - July 3 2010}
}

@ARTICLE{2020NatMe..17..261V,
       author = {{Virtanen}, Pauli and {Gommers}, Ralf and {Oliphant}, Travis E. and {Haberland}, Matt and {Reddy}, Tyler and {Cournapeau}, David and {Burovski}, Evgeni and {Peterson}, Pearu and {Weckesser}, Warren and {Bright}, Jonathan and {van der Walt}, St{\'e}fan J. and {Brett}, Matthew and {Wilson}, Joshua and {Millman}, K. Jarrod and {Mayorov}, Nikolay and {Nelson}, Andrew R.~J. and {Jones}, Eric and {Kern}, Robert and {Larson}, Eric and {Carey}, C.~J. and {Polat}, {\.I}lhan and {Feng}, Yu and {Moore}, Eric W. and {VanderPlas}, Jake and {Laxalde}, Denis and {Perktold}, Josef and {Cimrman}, Robert and {Henriksen}, Ian and {Quintero}, E.~A. and {Harris}, Charles R. and {Archibald}, Anne M. and {Ribeiro}, Ant{\^o}nio H. and {Pedregosa}, Fabian and {van Mulbregt}, Paul and {SciPy 1. 0 Contributors}},
        title = "{SciPy 1.0: fundamental algorithms for scientific computing in Python}",
      journal = {Nature Methods},
         year = 2020,
        month = feb,
       volume = {17},
        pages = {261-272},
          doi = {10.1038/s41592-019-0686-2},
archivePrefix = {arXiv},
       eprint = {1907.10121},
 primaryClass = {cs.MS},
       adsurl = {https://ui.adsabs.harvard.edu/abs/2020NatMe..17..261V}
}

@ARTICLE{2017A&A...598A..84A,
       author = {{Almeida}, L.~A. and {Sana}, H. and {Taylor}, W. and {Barb{\'a}}, R. and {Bonanos}, A.~Z. and {Crowther}, P. and {Damineli}, A. and {de Koter}, A. and {de Mink}, S.~E. and {Evans}, C.~J. and et al.},
        title = "{The Tarantula Massive Binary Monitoring. I. Observational campaign and OB-type spectroscopic binaries}",
      journal = {\aap},
         year = 2017,
        month = feb,
       volume = {598},
          eid = {A84},
        pages = {A84},
          doi = {10.1051/0004-6361/201629844},
archivePrefix = {arXiv},
       eprint = {1610.03500},
 primaryClass = {astro-ph.SR},
       adsurl = {https://scixplorer.org/abs/2017A&A...598A..84A}
}

@ARTICLE{2023A&A...677L...9J,
       author = {{Janssens}, S. and {Shenar}, T. and {Degenaar}, N. and {Bodensteiner}, J. and {Sana}, H. and {Audenaert}, J. and {Frost}, A.~J.},
        title = "{MWC 656 is unlikely to contain a black hole}",
      journal = {\aap},
         year = 2023,
        month = sep,
       volume = {677},
          eid = {L9},
        pages = {L9},
          doi = {10.1051/0004-6361/202347318},
archivePrefix = {arXiv},
       eprint = {2308.08642},
 primaryClass = {astro-ph.SR},
       adsurl = {https://scixplorer.org/abs/2023A&A...677L...9J}
}

@ARTICLE{2015RAA....15.1095L,
       author = {{Luo}, A.-Li and {Zhao}, Yong-Heng and {Zhao}, Gang and {Deng}, Li-Cai and {Liu}, Xiao-Wei and {Jing}, Yi-Peng and {Wang}, Gang and {Zhang}, Hao-Tong and {Shi}, Jian-Rong and {Cui}, Xiang-Qun and et al.},
        title = "{The first data release (DR1) of the LAMOST regular survey}",
      journal = {Research in Astronomy and Astrophysics},
         year = 2015,
        month = aug,
       volume = {15},
       number = {8},
          eid = {1095},
        pages = {1095},
          doi = {10.1088/1674-4527/15/8/002},
archivePrefix = {arXiv},
       eprint = {1505.01570},
 primaryClass = {astro-ph.GA},
       adsurl = {https://scixplorer.org/abs/2015RAA....15.1095L}
}

@ARTICLE{2026A&A...708A.187M,
       author = {{M{\"u}ller-Horn}, Johanna and {Ramachandran}, Varsha and {El-Badry}, Kareem and {Sander}, Andreas A.~C. and {Bodensteiner}, Julia and {Gies}, Douglas R. and {G{\"o}tberg}, Ylva and {Rivinius}, Thomas and {Shenar}, Tomer and {Sch{\"o}sser}, Elisa C. and et al.},
        title = "{Ultraviolet spectroscopy reveals a hot and luminous companion to the Be star+black hole candidate MWC 656}",
      journal = {\aap},
         year = 2026,
        month = apr,
       volume = {708},
          eid = {A187},
        pages = {A187},
          doi = {10.1051/0004-6361/202557960},
archivePrefix = {arXiv},
       eprint = {2601.14403},
 primaryClass = {astro-ph.SR},
       adsurl = {https://scixplorer.org/abs/2026A&A...708A.187M}
}

@ARTICLE{2020A&A...644A.104S,
       author = {{Strassmeier}, K.~G. and {Granzer}, T. and {Weber}, M. and {Kuschnig}, R. and {Pigulski}, A. and {Popowicz}, A. and {Moffat}, A.~F.~J. and {Wade}, G.~A. and {Zwintz}, K. and {Handler}, G.},
        title = "{BRITE photometry and STELLA spectroscopy of bright stars in Auriga: Rotation, pulsation, orbits, and eclipses{\ensuremath{\star}}}",
      journal = {\aap},
         year = 2020,
        month = dec,
       volume = {644},
          eid = {A104},
        pages = {A104},
          doi = {10.1051/0004-6361/202039310},
archivePrefix = {arXiv},
       eprint = {2010.10092},
 primaryClass = {astro-ph.SR},
       adsurl = {https://scixplorer.org/abs/2020A&A...644A.104S}
}

@ARTICLE{2017PASP..129c4002B,
       author = {{Brahm}, Rafael and {Jord{\'a}n}, Andr{\'e}s and {Espinoza}, N{\'e}stor},
        title = "{CERES: A Set of Automated Routines for Echelle Spectra}",
      journal = {\pasp},
         year = 2017,
        month = mar,
       volume = {129},
       number = {973},
        pages = {034002},
          doi = {10.1088/1538-3873/aa5455},
archivePrefix = {arXiv},
       eprint = {1609.02279},
 primaryClass = {astro-ph.IM},
       adsurl = {https://scixplorer.org/abs/2017PASP..129c4002B}
}

@ARTICLE{2011A&A...530A.108E,
       author = {{Evans}, C.~J. and {Taylor}, W.~D. and {H{\'e}nault-Brunet}, V. and {Sana}, H. and {de Koter}, A. and {Sim{\'o}n-D{\'\i}az}, S. and {Carraro}, G. and {Bagnoli}, T. and {Bastian}, N. and {Bestenlehner}, J.~M. and et al.},
        title = "{The VLT-FLAMES Tarantula Survey. I. Introduction and observational overview}",
      journal = {\aap},
         year = 2011,
        month = jun,
       volume = {530},
          eid = {A108},
        pages = {A108},
          doi = {10.1051/0004-6361/201116782},
archivePrefix = {arXiv},
       eprint = {1103.5386},
 primaryClass = {astro-ph.SR},
       adsurl = {https://scixplorer.org/abs/2011A&A...530A.108E}
}

@ARTICLE{2019MNRAS.487.1082C,
       author = {{Collier Cameron}, A. and {Mortier}, A. and {Phillips}, D. and {Dumusque}, X. and {Haywood}, R.~D. and {Langellier}, N. and {Watson}, C.~A. and {Cegla}, H.~M. and {Costes}, J. and {Charbonneau}, D. and et al.},
        title = "{Three years of Sun-as-a-star radial-velocity observations on the approach to solar minimum}",
      journal = {\mnras},
         year = 2019,
        month = jul,
       volume = {487},
       number = {1},
        pages = {1082-1100},
          doi = {10.1093/mnras/stz1215},
archivePrefix = {arXiv},
       eprint = {1904.12186},
 primaryClass = {astro-ph.SR},
       adsurl = {https://scixplorer.org/abs/2019MNRAS.487.1082C}
}

@ARTICLE{2020A&A...641A..43B,
       author = {{Bodensteiner}, J. and {Shenar}, T. and {Mahy}, L. and {Fabry}, M. and {Marchant}, P. and {Abdul-Masih}, M. and {Banyard}, G. and {Bowman}, D.~M. and {Dsilva}, K. and {Frost}, A.~J. and et al.},
        title = "{Is HR 6819 a triple system containing a black hole?. An alternative explanation}",
      journal = {\aap},
         year = 2020,
        month = sep,
       volume = {641},
          eid = {A43},
        pages = {A43},
          doi = {10.1051/0004-6361/202038682},
archivePrefix = {arXiv},
       eprint = {2006.10770},
 primaryClass = {astro-ph.SR},
       adsurl = {https://scixplorer.org/abs/2020A&A...641A..43B}
}

@ARTICLE{2022A&A...664A.159M,
       author = {{Mahy}, L. and {Sana}, H. and {Shenar}, T. and {Sen}, K. and {Langer}, N. and {Marchant}, P. and {Abdul-Masih}, M. and {Banyard}, G. and {Bodensteiner}, J. and {Bowman}, D.~M. and et al.},
        title = "{Identifying quiescent compact objects in massive Galactic single-lined spectroscopic binaries}",
      journal = {\aap},
         year = 2022,
        month = aug,
       volume = {664},
          eid = {A159},
        pages = {A159},
          doi = {10.1051/0004-6361/202243147},
archivePrefix = {arXiv},
       eprint = {2207.07752},
 primaryClass = {astro-ph.SR},
       adsurl = {https://scixplorer.org/abs/2022A&A...664A.159M}
}

@ARTICLE{2009MNRAS.396.1737P,
       author = {{P{\'a}l}, Andr{\'a}s},
        title = "{An analytical solution for Kepler's problem}",
      journal = {\mnras},
         year = 2009,
        month = jul,
       volume = {396},
       number = {3},
        pages = {1737-1742},
          doi = {10.1111/j.1365-2966.2009.14853.x},
archivePrefix = {arXiv},
       eprint = {0904.0324},
 primaryClass = {astro-ph.IM},
       adsurl = {https://scixplorer.org/abs/2009MNRAS.396.1737P}
}

@ARTICLE{2013PASP..125...83E,
       author = {{Eastman}, Jason and {Gaudi}, B. Scott and {Agol}, Eric},
        title = "{EXOFAST: A Fast Exoplanetary Fitting Suite in IDL}",
      journal = {\pasp},
         year = 2013,
        month = jan,
       volume = {125},
       number = {923},
        pages = {83},
          doi = {10.1086/669497},
archivePrefix = {arXiv},
       eprint = {1206.5798},
 primaryClass = {astro-ph.IM},
       adsurl = {https://scixplorer.org/abs/2013PASP..125...83E}
}

@ARTICLE{2021BayAn..16..667V,
       author = {{Vehtari}, Aki and {Gelman}, Andrew and {Simpson}, Daniel and {Carpenter}, Bob and {B{\"u}rkner}, Paul-Christian},
        title = "{Rank-normalization, folding, and localization: An improved R-hat for assessing convergence of MCMC (with Discussion)}",
      journal = {Bayesian Analysis},
         year = 2021,
        month = jun,
       volume = {16},
       number = {2},
        pages = {667-718},
          doi = {10.1214/20-BA1221},
archivePrefix = {arXiv},
       eprint = {1903.08008},
 primaryClass = {stat.CO},
       adsurl = {https://scixplorer.org/abs/2021BayAn..16..667V}
}
\bibliographystyle{aasjournalv7.1}

\appendix

\section{Orbital fitting procedure\label{appx:orb_fit}}

\subsection{Forward models\label{app:fwd_model}}

We considered four types of models: a five-parameter astrometric model (\texttt{5p}), an RV-only orbital model (\texttt{rv}), an astrometric orbital model (\texttt{ast}), and a joint astrometric and spectroscopic orbital model (\texttt{ast+rv}). The astrometric models follow the AL forward model described by Eq.~(D.2) of \citet{2026A&A...715A..50W}, and the RV models follow \citet{2025A&A...693A.124G}. For relative RV measurements, we introduce an additional constant velocity offset with respect to the absolute RVs.

The \texttt{ast+rv} model uses the same orbital parameters $P$, $e$, $\omega$, and $\phi$ for the astrometric and RV predictions, where $\phi$ is the mean anomaly at the reference epoch. We adopt the reference epoch $t_{\rm ref}=\mathrm{J2017.5}=2457936.875$ in BJD (TCB). While the RV semi-amplitude $K_1$ is a free parameter in the \texttt{rv} model, it is determined in the joint model by
\begin{align}
    K_1 = \frac{2\pi a_1^\prime\sin i}{P\sqrt{1-e^2}},
    \label{eq:rv_semi_amplitude}
\end{align}
where $a_1^\prime$ is the physical semi-major axis of the primary, related to its angular semi-major axis $a_1$ and the parallax $\varpi$ through $a_1^\prime/\mathrm{AU}=a_1/\varpi$.

\subsection{Dark- and luminous-companion models\label{appx:companion_models}}

Under the dark-companion assumption, the photocentric semi-major axis $a_0$ equals the angular semi-major axis $a_1$ of the primary. For a luminous companion, however, the photocentric orbit depends on both the mass ratio $q=M_2/M_1$ and the \emph{Gaia} $G$-band flux ratio $f_G=\mathcal{F}_{2,G}/\mathcal{F}_{1,G}$. We define the mass and flux fractions of the secondary as
\begin{align}
    \beta_q=\frac{q}{1+q}, \qquad \beta_f=\frac{f_G}{1+f_G}.
\end{align}
In terms of the angular semi-major axis of the relative orbit $a_{\rm rel}$, the primary and photocentric semi-major axes are
\begin{align}
    a_1=\beta_q a_{\rm rel}, \qquad
    a_{0,\rm signed}=(\beta_q-\beta_f)a_{\rm rel}, \qquad
    a_0=|a_{0,\rm signed}|,
    \label{eq:photocenter}
\end{align}
assuming constant component fluxes.

In the luminous-companion models, we replace $a_0$ with $a_{\rm rel}$, $q$, and $f_G$ as sampling parameters. The astrometric predictions use $a_{0,\rm signed}$ in the Thiele--Innes constants \citep{2009ApJS..182..205W}, while the RV semi-amplitude is calculated using $a_1$ in Eq.~\eqref{eq:rv_semi_amplitude}. Retaining the sign of $a_{0,\rm signed}$ accounts for the reversal of the photocentric orbit relative to the primary's orbit when $f_G>q$. We denote the dark-companion models as $\texttt{ast}_{\rm d}$ and $\texttt{ast+rv}_{\rm d}$, and the luminous-companion models as $\texttt{ast}_{\rm l}$ and $\texttt{ast+rv}_{\rm l}$.

\subsection{Likelihood\label{appx:likelihood}}

We assumed independent Gaussian measurement errors and introduced astrometric and RV jitter terms, $J_{\rm AL}$ and $J_{\rm RV}$, to account for additional scatter. The effective variances are
\begin{align}
    s_{{\rm AL},j}^2=\sigma_{{\rm AL},j}^2+J_{\rm AL}^2,
    \qquad
    s_{{\rm RV},j}^2=\sigma_{{\rm RV},j}^2+J_{\rm RV}^2.
\end{align}
All RV measurements in a given fit share one jitter term. The log-likelihood is
\begin{align}
    \ln\mathcal{L}(\boldsymbol{\theta})=-\frac{1}{2}\sum_{\rm type}\sum_{j\in \rm type}\left[\frac{[y_j-p_j(\boldsymbol{\theta})]^2}{s_j^2}+\ln(2\pi s_j^2)\right],
    \label{eq:likelihood}
\end{align}
where $y_j$ and $p_j(\boldsymbol{\theta})$ are the observed and predicted AL abscissae or RVs, respectively, and ``type'' runs over the types of observations included in each model.

\subsection{Priors and posterior sampling\label{appx:priors}}

Table~\ref{tab:priors} summarizes the priors used in each model. The target-specific priors are based on the \emph{Gaia} DR3 astrometric parameters and the published orbital parameters listed in Table~\ref{tab:sample_properties}.

\sbox{\MLUcitation}{\small\citep{2026A&A...714A.288B}}
\begin{deluxetable}{ll|ll}
    \tabletypesize{\small}
    \tablewidth{0pt}
    \tablecaption{Prior distributions of the model parameters.\label{tab:priors}}
    \tablehead{Parameter & Unit & Prior & Applicable models}
    \tablecolumns{4}
    \startdata
        $\Delta\alpha^\ast,\Delta\delta$ & mas & $\mathcal{N}(0,5)$ & \texttt{5p}, \texttt{ast}, \texttt{ast+rv} \\
        $\mu_{\alpha^\ast},\mu_\delta$ & mas/yr & $\mathcal{N}(\mu_{\rm DR3},5)$ & \texttt{5p}, \texttt{ast}, \texttt{ast+rv} \\
        $\varpi$ & mas & $\mathcal{N}_T(\varpi_{\rm DR3},\max(0.5,3\sigma_{\varpi,\rm DR3});0,5)$ & \texttt{5p}, \texttt{ast}, \texttt{ast+rv} \\
        $\varpi$\textsuperscript{a} & mas & $\mathcal{MLU}(0,0.1,5)$ & \texttt{5p}, \texttt{ast}, \texttt{ast+rv} \\
        $J_{\rm AL}$ & mas & $\mathcal{MLU}(0,0.01,10)$ & \texttt{5p}, \texttt{ast}, \texttt{ast+rv} \\
        \hline
        $P$ & day & $\mathcal{U}(0.95P_{\rm ref},1.05P_{\rm ref})$ & \texttt{rv}, \texttt{ast}, \texttt{ast+rv} \\
        $e$\textsuperscript{b} & --- & $\mathcal{N}_T(e_c,0.1;0,1)$ & \texttt{rv}, \texttt{ast}, \texttt{ast+rv} \\
        $\cos i$ & --- & $\mathcal{U}(-1,1)$ & \texttt{ast}, \texttt{ast+rv} \\
        $\Omega$ & rad & $\mathcal{U}(0,\pi)$ & \texttt{ast} \\
        $\Omega$ & rad & $\mathcal{U}(0,2\pi)$ & \texttt{ast+rv} \\
        $\omega,\phi$ & rad & $\mathcal{U}(0,2\pi)$ & \texttt{rv} \\
        $\lambda=\omega+\phi$ & rad & $\mathcal{U}(0,2\pi)$ & \texttt{ast}, \texttt{ast+rv} \\
        \hline
        $a_0$\textsuperscript{c} & mas & $\mathcal{U}(0.2a_{1,\rm ref},5a_{1,\rm ref})$ & $\texttt{ast}_{\rm d}$, $\texttt{ast+rv}_{\rm d}$ \\
        $a_0$\textsuperscript{d} & mas & $\mathcal{MLU}(0,0.05,10)$ & $\texttt{ast}_{\rm d}$, $\texttt{ast+rv}_{\rm d}$ \\
        $a_{\rm rel}$ & mas & $\mathcal{MLU}(0,0.05,10)$ & $\texttt{ast}_{\rm l}$, $\texttt{ast+rv}_{\rm l}$ \\
        $q,f_G$ & --- & See Table~\ref{tab:luminous_priors} & $\texttt{ast}_{\rm l}$, $\texttt{ast+rv}_{\rm l}$ \\
        \hline
        $K_1$ & km/s & $\mathcal{LU}(0.1,100)$ & \texttt{rv} \\
        $\gamma$\textsuperscript{e} & km/s & $\mathcal{N}(\gamma_{\rm ref},3\sigma_{\gamma,\rm ref})$ & \texttt{rv}, \texttt{ast+rv} \\
        $\gamma$\textsuperscript{f} & km/s & $\mathcal{U}(-100,100)$ & \texttt{rv}, \texttt{ast+rv} \\
        $J_{\rm RV}$ & km/s & $\mathcal{MLU}(0,0.1,2\max_j\sigma_{{\rm RV},j})$ & \texttt{rv}, \texttt{ast+rv} \\
        $\Delta v_{\rm rel}$\textsuperscript{g} & km/s & $\mathcal{U}(-W_{\rm RV},W_{\rm RV})$ & \texttt{rv}, \texttt{ast+rv} \\
    \enddata

    \tablecomments{$\mathcal{N}(\mu,\sigma)$ denotes a normal distribution with mean $\mu$ and standard deviation $\sigma$, and $\mathcal{N}_T(\mu,\sigma;l,u)$ denotes its truncation to the interval $[l,u]$. $\mathcal{U}$ and $\mathcal{LU}$ denote uniform and log-uniform distributions, respectively. $\mathcal{MLU}(l,r,u)$ denotes a modified log-uniform distribution between $l$ and $u$ with a transition scale $r$ \usebox{\MLUcitation}. Uniform angular priors are periodic. The labels \texttt{ast} and \texttt{ast+rv} without a subscript include both dark- and luminous-companion models unless otherwise specified.}
    \tablenotetext{a}{Only for VFTS~243, which has a negative parallax in the \emph{Gaia} DR3 catalog.}
    \tablenotetext{b}{$e_c=0.01$ for targets with circular published orbits (BG~Gem, V723~Mon, and J0412), and $e_c=e_{\rm ref}$ for all other targets.}
    \tablenotetext{c}{Targets with a published inclination and an estimate of the primary's semi-major axis $a_{1,\rm ref}$ (G3425, \emph{Gaia} BH1--3, HR~6819).}
    \tablenotetext{d}{Targets without a published inclination and an estimate of the primary's semi-major axis $a_{1,\rm ref}$ (MWC~656, J0521, V723~Mon, ALS~8814, BG~Gem, VFTS~243, J0412, HD~130298, and BE~Lyn).}
    \tablenotetext{e}{Targets with a published systemic velocity and its uncertainty (MWC~656, V723~Mon, \emph{Gaia} BH1--3, VFTS~243, J0412, HD~130298, and HR~6819).}
    \tablenotetext{f}{Targets without a published systemic velocity or its associated uncertainty (J0521, ALS~8814, G3425, BG~Gem, BE~Lyn).}
    \tablenotetext{g}{Fits containing relative RV measurements (MWC~656 and J0521), where $W_{\rm RV}$ is the difference between the maximum and minimum RV measurements included in the fit.}
\end{deluxetable}

We centered the proper-motion and parallax priors on the \emph{Gaia} DR3 values, with broadened uncertainties as specified in Table~\ref{tab:priors}. For VFTS~243, which has a negative DR3 parallax, we instead used a modified log-uniform prior. The period prior spans $\pm5\%$ of the published period, while the eccentricity prior is a truncated normal distribution centered on the reference value with a standard deviation of 0.1. For circular reference orbits, we set the prior center to 0.01, allowing nonzero eccentricity. When a published systemic velocity and its uncertainty are available, we adopt a Gaussian prior with three times the reported uncertainty. Otherwise, we adopted a uniform prior.

For the dark-companion models, we estimate the reference angular semi-major axis $a_{1,\rm ref}$ from the published orbital solution and DR3 parallax when a reference inclination is available, using Eq.~\eqref{eq:rv_semi_amplitude}. We then adopt a uniform prior on $a_0$ over $[0.2a_{1,\rm ref},5a_{1,\rm ref}]$. For the remaining targets, we use a modified log-uniform prior on $a_0$.

We set the upper bound of the RV jitter prior to twice the largest RV uncertainty in each fit. For data sets containing relative RV measurements, we also fit a constant velocity offset with a uniform prior over $[-W_{\rm RV},W_{\rm RV}]$, where $W_{\rm RV}$ is the range of the RV measurements included in the fit.

For the luminous-companion models, we used a modified log-uniform prior on the relative semi-major axis $a_{\rm rel}$ over $[0,10]$~mas, with a transition point at 0.05~mas. The mass-ratio and flux-ratio priors for the seven binaries are listed in Table~\ref{tab:luminous_priors}.

Where a published measurement of the inverse mass ratio $M_1/M_2$ is available, we adopt a truncated Gaussian prior on this quantity and transform it to $q=M_2/M_1$, accounting for asymmetric uncertainties where applicable. For binaries without a sufficiently precise mass-ratio measurement, we use broader uniform priors on $q$. Since the published flux ratios generally refer to passbands other than the \emph{Gaia} $G$ band, we use broad uniform priors on $f_G$ rather than treating them as direct $G$-band measurements.

For MWC~656, \citet{2026A&A...708A.187M} measured $M_{\rm Be}/M_2=5.25^{+0.91}_{-0.98}$ from the RV variations of the He~I absorption and He~II emission lines.
Their composite spectral models suggest that the companion contributes approximately 10--15\% of the ultraviolet flux but less than 5\% of the optical flux.
We use a broader uniform prior of $f_G\in[0,0.2]$, allowing for uncertainty in its contribution to the \emph{Gaia} $G$ band.

For J0521, \citet{2024ApJ...976..131B} modeled the binary as a red giant of approximately $1\,M_\odot$ and a subgiant companion of $1.1$--$1.6\,M_\odot$.
These masses come from stellar evolutionary models rather than a dynamical mass-ratio measurement. To allow for uncertainty in the dynamic mass ratio, we adopt a broad uniform prior of $q\in[0.5,5]$. Their spectral models suggest that the red giant dominates the optical flux, motivating a uniform prior of $f_G\in[0,0.3]$.

For V723~Mon, \citet{2022MNRAS.512.5620E} estimated $M_1/M_2\lesssim0.17$ from the companion's RV variations, corresponding to $q\gtrsim5.9$.
Given the uncertainty in this measurement, we adopt a uniform prior of $q\in[5,10]$. They also estimated that the companion contributes approximately 45\% of the total flux at 7000~\AA, equivalent to a secondary-to-primary flux ratio of approximately 0.82. We use a wider interval of $f_G\in[0.5,3]$ to account for the difference in passbands.

For ALS~8814, \citet{2025OJAp....8E.128E} reported RV semi-amplitudes of $51.6\pm1.5$ and $24.1\pm1.6$~km\,s$^{-1}$ for the two components, suggesting a mass ratio of approximately two. Since the inferred companion RV amplitude depends
on the spectral lines used,
we adopt a broad uniform prior of $q\in[1,5]$. Their spectral analysis also suggests comparable optical fluxes from the two stars, for which we use $f_G\sim\mathcal{U}(0.2,5)$.

For J0412, \citet{2022MNRAS.512.5620E} measured $M_1/M_2=0.198\pm0.005$ from double-lined spectroscopy.
Their composite spectral models show that the secondary-to-primary flux ratio increases toward shorter wavelengths, from approximately 0.25 in the $H$ band to 0.54 in the $r$ band and unity at 5000~\AA.
We adopt a uniform prior of $f_G\in[0.2,2]$ to cover this wavelength dependence.

For HR~6819, we adopt the inverse mass ratio $M_1/M_2=M_{\rm pre-sd}/M_{\rm Be}=0.0638\pm0.0044$ from the combined interferometric and RV solution of \citet{2025A&A...694A.208K}.
Their interferometric observations indicate that the stripped star contributes $43.9\pm1.3\%$ of the total $K$-band continuum flux. This corresponds to a Be-to-stripped-star flux ratio of approximately 1.28.
We adopt $f_G\sim\mathcal{U}(0.5,2.5)$.

For BG~Gem, \citet{2002AJ....124.1054K} estimated a mass ratio of $M_1/M_2=0.22\pm0.07$ by interpreting the RV variations of the H$\beta$ emission as tracing the orbital motion of the more massive component. Since this interpretation depends on the origin of the disk emission, we adopt a broader uniform prior of $q\in[2,15]$. We use a uniform prior of $f_G\in[0,0.5]$ to explore the possible flux contribution associated with the companion.

\begin{deluxetable}{ll|ll}
    \tablecaption{Mass-ratio and flux-ratio priors adopted for the luminous-companion models.\label{tab:luminous_priors}}
    \tabletypesize{\small}
    \tablewidth{0pt}
    \tablehead{\emph{Gaia} DR4 \texttt{source\_id} & Alias & Mass-ratio prior & $f_G$ prior}
    \tablecolumns{4}
    \startdata
        207628584632757632 & J0521 & $q\sim\mathcal{U}(0.5,5)$ & $\mathcal{U}(0,0.3)$ \\
        490450875403620352 & J0412 & $\frac{1}{q}\sim\mathcal{N}_T(0.198,0.005;0.025,40)$ & $\mathcal{U}(0.2,2)$ \\
        1982359580155628160 & MWC~656 & $\frac{1}{q}\sim\mathcal{N}_T(5.25^{+0.91}_{-0.98};0.025,40)$ & $\mathcal{U}(0,0.2)$ \\
        3104145904761393408 & V723~Mon & $q\sim\mathcal{U}(5,10)$ & $\mathcal{U}(0.5,3)$ \\
        3425138463244391680 & ALS~8814 & $q\sim\mathcal{U}(1,5)$ & $\mathcal{U}(0.2,5)$ \\
        3430457002856349952 & BG~Gem & $q\sim\mathcal{U}(2,15)$ & $\mathcal{U}(0,0.5)$ \\
        6649357561810851328 & HR~6819 & $\frac{1}{q}\sim\mathcal{N}_T(0.0638,0.0044;0.025,40)$ & $\mathcal{U}(0.5,2.5)$ \\
    \enddata
    \tablecomments{
        $q=M_2/M_1$ is the mass ratio and $f_G=F_{2,G}/F_{1,G}$ is the \emph{Gaia} $G$-band flux ratio. When the literature reports the inverse mass ratio $M_1/M_2$, we adopt a truncated Gaussian prior on this quantity.
    }
\end{deluxetable}

For the \texttt{rv} model, we sampled $P$, $K_1$, $e$, $\omega$, $\phi$, $\gamma$, and $J_{\rm RV}$ directly, together with a velocity offset when needed. For the astrometric orbital models, we used the mean longitude $\lambda=\omega+\phi$ at the reference epoch \citep{2009MNRAS.396.1737P}. We parameterized eccentricity and the argument of periastron using $\sqrt{e}\cos\omega$ and $\sqrt{e}\sin\omega$ to improve sampling near circular orbits \citep{2013PASP..125...83E}, while retaining the eccentricity prior given in Table~\ref{tab:priors}.

For astrometry alone, the transformation $(\Omega,\omega)\rightarrow(\Omega+\pi,\omega+\pi)$ leaves the projected orbit unchanged. We therefore restricted $\Omega$ to $[0,\pi)$ in the \texttt{ast} models and sampled the eccentricity coordinates and mean longitude relative to $\Omega$. The joint models use the full interval $[0,2\pi)$. For the luminous-companion models, we sampled the mass and flux fractions $\beta_q=\frac{q}{1+q}$ and $\beta_f=\frac{f_{G}}{1+f_{G}}$.

We used the No-U-Turn sampler implemented in \texttt{Octofitter} \citep{2023AJ....166..164T}. We used its initialization and supplied initial guesses for the companion's mass and flux fractions in the luminous-companion models. Each fit used four chains with 1000 warm-up steps per chain. We retained a total of 4000, 8000, 8000, and 12000 posterior samples for the \texttt{5p}, \texttt{rv}, \texttt{ast}, and \texttt{ast+rv} models after warm-up, respectively.

We monitored convergence using the rank-normalized split $\hat{R}$ statistic \citep{2021BayAn..16..667V}. We considered the chains to have converged when $\hat{R}$ was below 1.01 for every monitored parameter. Unless otherwise stated, we report posterior medians and central 68\% credible intervals.

\subsection{Dynamical mass inference\label{app:mass_inference}}

From the RV-only orbital solutions, we calculate the spectroscopic mass function as
\begin{align}
    f_{M,\rm RV}=\frac{PK_1^3(1-e^2)^{3/2}}{2\pi G}=\frac{M_2^3\sin^3 i}{(M_1+M_2)^2}.
    \label{eq:rv_mass_function}
\end{align}

For the astrometric and joint orbital solutions, we define the astrometric mass function as
\begin{align}
    f_M=\left(M_1+M_2\right)\left|\beta_q-\beta_f\right|^3=\frac{(a_0/\varpi)^3}{(P/\mathrm{yr})^2}\,M_\odot.
    \label{eq:ast_mass_function}
\end{align}
For a dark companion, $a_0=a_1$, so $f_{M,\rm RV}=f_M\sin^3 i$ and $f_M=M_2^3/(M_1+M_2)^2$. For each adopted $M_1$, we solve the latter relation for $M_2$ in each posterior sample. Since $M_2>f_M$ for any positive $M_1$, the fifth percentile of $f_M$ gives a conservative 95\% lower credible bound on $M_2$.

For the luminous-companion models, we calculate the total mass from the relative orbit using
\begin{align}
    M_{\rm tot}=\frac{(a_{\rm rel}/\varpi)^3}{(P/{\rm yr})^2}\,M_\odot.
\end{align}
The individual component masses are then given by
\begin{align}
    M_1=(1-\beta_q)M_{\rm tot},
    \qquad
    M_2=\beta_q M_{\rm tot}.
    \label{eq:luminous_masses}
\end{align}
We evaluate these expressions for each retained posterior sample, thereby accounting for the correlations between the fitted parameters.

\end{document}